%% file: SlicerDSpace_arXiv.tex
\documentclass{article}

\usepackage{iftex}
\ifPDFTeX
  \pdfoutput=1
  \usepackage[utf8]{inputenc}
  \usepackage[T1]{fontenc}
\fi

\usepackage{PRIMEarxiv}
\usepackage{fontawesome5}

\ifPDFTeX
\else
  \usepackage{fontspec}
\fi

\usepackage{amsmath,amsfonts}
\usepackage{booktabs,array,multirow}
\usepackage{graphicx}
\usepackage{xcolor}
\usepackage{xurl}
\usepackage{nicefrac}
\usepackage{microtype}
\usepackage{fancyhdr}
\usepackage{setspace}
\usepackage{caption}
\usepackage{enumitem}
\usepackage[numbers,sort&compress]{natbib}
\usepackage{hyperref}

\definecolor{linkblue}{HTML}{1B4F72}
\definecolor{framegray}{HTML}{C8C6BC}
\hypersetup{
  colorlinks=true,
  linkcolor=linkblue,
  citecolor=linkblue,
  urlcolor=linkblue,
  pdftitle={SlicerDSpace: A Diffusion MRI Framework for Brain Microstructure and Connectivity Analyses with T1w-Free Anatomical Priors in Diffusion Space},
  pdfauthor={Chengjin Li, Wenjun Ji, Wei Zhang, Xiaofan Wang, Xi Zhu, Yijie Li, Fan Zhang}
}

\graphicspath{{figures/}}
\newcommand{\panelbox}[1]{\fcolorbox{framegray}{white}{#1}}
\title{\textbf{SlicerDSpace: A Diffusion MRI Framework for Brain Microstructure and Connectivity Analyses with T1w-Free Anatomical Priors in Diffusion Space}}

\author{
  Chengjin Li \\
  \And
  Wenjun Ji \\
  \And
  Wei Zhang \\
  \And
  Xiaofan Wang \\
  \AND
  Xi Zhu \\
  \And
  Yijie Li \\
  \And
  Fan Zhang\,\textsuperscript{\faEnvelope} \\
  \AND
  \normalfont\small University of Electronic Science and Technology of China, Chengdu, China \\
  \normalfont\small \textsuperscript{\faEnvelope}\,Correspondence: \texttt{\href{mailto:zhangfanmark@gmail.com}{zhangfanmark@gmail.com}}\vspace{-1.6em}
}

\begin{document}
\maketitle

\begin{abstract}
Diffusion MRI (dMRI) analyses often require anatomical priors, including tissue segmentations, brain parcellations, and cortical surfaces, that are typically derived from T1-weighted (T1w) images and registered to diffusion space. This dependence limits studies lacking paired T1w scans and can introduce cross-modality registration errors. Here, we present SlicerDSpace, an integrated dMRI processing and analysis framework that derives and applies the anatomical priors directly in native diffusion space without relying on T1w images. SlicerDSpace is built upon our previously developed deep learning models: \textit{DDSeg} for tissue segmentation into white matter/grey matter/cerebrospinal fluid; \textit{DDParcel} for brain parcellation into over 100 anatomical cortical and subcortical regions; and \textit{DDSurfer} for reconstruction of white matter and pial surfaces---all derived directly from dMRI data. Leveraging these anatomical priors, SlicerDSpace enables downstream microstructure and connectivity analyses, such as regional microstructural measurements, anatomically constrained tractography, and structural connectomes, without additional T1w data. SlicerDSpace is implemented as a 3D Slicer extension, providing both a user-friendly graphical user interface (GUI) for single-dataset processing and a command-line interface for batch processing. We demonstrate and evaluate the framework on retrospective human dMRI datasets across microstructure, tractography, fibre-bundle, connectome, and multi-subject batch analyses. Software and documentation are available at \urlstyle{same}\url{https://neurodmri.github.io/SlicerDSpace}.
\end{abstract}


\section{Introduction}

Diffusion magnetic resonance imaging (dMRI) is an advanced, non-invasive neuroimaging modality that probes tissue microstructure and structural connectivity \textit{in vivo} by measuring water displacement within the brain \cite{Basser1994DTI,Basser2000Tractography}. dMRI enables a wide range of neuroimaging analyses, including diffusion modelling for quantitative microstructural characterisation \cite{Basser1994DTI,Novikov2019Microstructure}, fibre tractography for reconstructing white-matter pathways \cite{Basser2000Tractography,Jeurissen2019Tractography}, and structural connectomics \cite{Sotiropoulos2019Connectomes}, with neuroscientific and clinical applications spanning brain development \cite{Lebel2011Development}, ageing \cite{Yeatman2014Lifespan}, and diseases \cite{Ciccarelli2008Disorders,Essayed2017Neurosurgery}.

In practice, many dMRI tasks require anatomical priors, typically provided as tissue segmentations, anatomical parcellations or cortical surfaces, to supply structural context and constraints. For example, characterising regional microstructural properties of the brain requires segmentation of regions of interest (ROIs) \cite{Zhang2021DDSeg,Zhang2024DDParcel}; anatomically constrained tractography (ACT) uses tissue-type segmentations to guide streamline propagation and termination \cite{Smith2012ACT}; and surface-guided tracking uses cortical geometry to reconstruct short association fibres (SAF) \cite{Shastin2022SAF}; structural connectome construction uses a brain parcellation to define network nodes and assign streamline endpoints \cite{Yeh2019ConnectomeAssignment}.

Conventionally, the widely used strategy to obtain such anatomical priors is from anatomical T1-weighted (T1w) images, which offer high spatial resolution and tissue contrast. However, this strategy requires an inter-modality registration to align the dMRI and T1w data, which is often compromised by echo-planar imaging (EPI) distortions \cite{Andersson2003Topup} and the lower resolution of dMRI data. This leads to potential misalignment of anatomical priors in dMRI space. Moreover, the T1w-based strategy may be inapplicable because it requires an anatomical T1w scan from the same subject, which can be unavailable for various technical or procedural reasons. As a result, there is a strong need for a framework that circumvents the requirement for T1w data and supports studies using dMRI alone.

In this work, we present a T1w-free dMRI processing framework, SlicerDSpace, that enables multiple widely used computational dMRI tasks originally requiring T1w data. The framework leverages our recent deep learning advances to perform coarse-to-fine brain segmentation, parcellation, and cortical surface reconstruction directly from dMRI data. Using these anatomical priors, SlicerDSpace supports multiple downstream tasks, including microstructural modelling, tractography, bundle analysis, and structural connectivity. We implement the framework within 3D Slicer \cite{Fedorov2012Slicer}, an open-source, extensible platform for medical image visualisation, processing, and analysis that offers a modular environment for integrating diverse imaging algorithms and computational tools. Integration with 3D Slicer provides SlicerDSpace with a user-friendly interface, access to a broad user and developer community, and a unified system for tasks that are typically distributed across separate software packages.

\subsection{Background and Development of SlicerDSpace}

The development of SlicerDSpace builds on our group's sustained efforts to identify anatomical structures directly from dMRI, eliminating the dependence on T1w images. Specifically, our group provides three deep learning models: DDSeg \cite{Zhang2021DDSeg} for tissue segmentation into white matter/grey matter/cerebrospinal fluid (CSF), DDParcel \cite{Zhang2024DDParcel} for brain parcellation into over 100 anatomical cortical and subcortical regions, and DDSurfer \cite{Li2026DDSurfer} for reconstruction of white matter and pial surfaces. A common feature of these models is their use of the unique multi-parameter characteristics of dMRI (e.g., FA, MD, tensor eigenvalues), where each parameter provides distinct structural information for delineating specific brain structures. As a result, they can achieve accurate anatomical delineation from dMRI---previously requiring T1w data with superior anatomical contrast. Together, these models provide complementary anatomical priors across coarse-to-fine scales in native diffusion space, establishing a foundation for T1w-free dMRI analysis.

SlicerDSpace also builds on our software development efforts, which provide the underlying infrastructure for its implementation. 3D Slicer \cite{Fedorov2012Slicer} (\url{https://www.slicer.org}) is an open-source platform for medical image computing and visualisation, offering an extensible modular architecture, interactive visualisation and Python-based processing capabilities. Built upon this platform, SlicerDMRI \cite{Zhang2020SlicerDMRI} (\url{http://dmri.slicer.org}) is designed specifically for dMRI analysis and white matter tractography. It supports standard dMRI processing, such as data I/O and format conversion, diffusion tensor modelling, and streamline tractography. SlicerDMRI also supports advanced computational tools, including multi-tensor Unscented Kalman Filtering (UKF) tractography \cite{Malcolm2009UKF,Malcolm2010UKF}, which enables sensitive fibre tracking within crossing-fibre regions and demonstrates improved tract reconstruction in challenging structures such as peritumoural regions \cite{Chen2016UKFCST,Gong2018FreeWaterEdema} and superficial white matter (SWM) \cite{Zhang2024SWM}.

Beyond software development, our group also contributes a range of computational dMRI methods that provide the technical basis for integrating the derived anatomical priors with downstream analyses. For microstructural modelling, our group provides MK-Curve \cite{Zhang2019MKCurve}, which identifies and corrects abnormal signals for diffusion kurtosis imaging (DKI) \cite{Jensen2005DKI} modelling, and interstitial free-water (iFW) \cite{Cho2024iFW}, which extends traditional free-water modelling \cite{Pasternak2009FreeWater} by eliminating the cerebrospinal fluid contribution. For white matter connectivity analysis, we integrate the WhiteMatterAnalysis (WMA) pipeline \cite{ODonnell2007WMA,ODonnell2012WMAReg}, which performs whole-brain streamline clustering to identify anatomically coherent tract clusters, and TractCloud \cite{Xue2023TractCloud}, which enables efficient anatomical tract identification with reference to our brain atlases, including the O'Donnell Research Group (ORG) atlas \cite{Zhang2018ORGAtlas}, the East--West white-matter atlas \cite{Li2024CrossPopAtlas}, and the neonatal/adult brain atlas (NABA) \cite{Zhang2026NeonateAdultAtlas}.

Last but not least, SlicerDSpace also benefits from the broader community efforts of other research groups. For data preprocessing, we adopt brain masking using the CNN-Diffusion-MRIBrain-Segmentation tool \cite{Palanivelu2020PNLCNN,CetinKarayumak2024ABCD} provided by the Psychiatry Neuroimaging Laboratory (PNL); DWI denoising using Marchenko--Pastur principal component analysis (MP-PCA) \cite{Veraart2016MPPCA} as provided in DIPY \cite{Garyfallidis2014DIPY}; and eddy-current and motion correction using \texttt{eddy} \cite{Andersson2016Eddy}, as well as EPI distortion correction using \texttt{topup} \cite{Andersson2003Topup}, as provided in FSL \cite{Jenkinson2012FSL}. We also use the microstructural modelling tools in DIPY \cite{Garyfallidis2014DIPY}, which support a broad range of methods---from traditional DTI to advanced techniques including free-water imaging (FW) \cite{Pasternak2009FreeWater} and diffusion kurtosis imaging (DKI) \cite{Jensen2005DKI}. For connectivity analysis, we leverage MRtrix3 \cite{Tournier2019MRtrix3}, which provides various forms of tractography---including the widely used constrained spherical deconvolution (CSD)-based fibre orientation distribution (FOD) estimation \cite{Tournier2007CSD,Jeurissen2014MSMTCSD}, second-order integration over FODs (iFOD2) for fibre tracking \cite{Tournier2010iFOD2}, and anatomically constrained tractography (ACT) \cite{Smith2012ACT} and spherical-deconvolution informed filtering of tractograms 2 (SIFT2) \cite{Smith2015SIFT2} methods for improved anatomical plausibility and quantitative connectivity estimation, respectively. We also leverage stand-alone code packages, including AMICO \cite{Daducci2015AMICO} for accelerated neurite orientation dispersion and density imaging (NODDI) \cite{Zhang2012NODDI}, surface-guided short association fibre (SAF) tracking for superficial white-matter (SWM) reconstruction, and the white matter query language (WMQL) \cite{Wassermann2016WMQL} for identifying fibre bundles through anatomical queries.

Overall, building on this existing work, SlicerDSpace provides a unified framework that integrates data processing, anatomical reconstruction, microstructural modelling, tractography, fibre-bundle analysis, and structural connectomics into a single workflow with automated execution, quality control, and interactive result review.

\subsection{Comparison to Other Methods}

Existing dMRI software packages and pipelines differ in their anatomical referencing strategies, analytical scope and degree of workflow integration. Table~\ref{tab:1} compares SlicerDSpace with representative neuroimaging tools across anatomical priors, microstructural modelling, tractography, fibre-bundle analysis, connectivity estimation and user interfaces.

\noindent\textbf{Anatomical priors.} Established workflows differ in how they obtain subject-specific anatomical priors. Automated pipelines such as TRACULA \cite{Yendiki2011TRACULA}, QSIPrep \cite{Cieslak2021QSIPrep}, QSIRecon \cite{Cieslak2026HBCD} and TractoFlow \cite{Theaud2020TractoFlow} typically rely on T1w-derived segmentations or parcellations, whereas toolkits such as MRtrix3 \cite{Tournier2019MRtrix3} and DIPY \cite{Garyfallidis2014DIPY} also accept user-supplied structural priors for anatomically constrained tracking or connectome generation. When anatomical labels or surfaces are transferred from T1w space, EPI susceptibility distortions and resolution differences can introduce cross-modality misalignment \cite{Andersson2003Topup}, and workflows lacking an acceptable T1w scan cannot run T1w-dependent stages. SlicerDSpace generates tissue segmentations, anatomical parcellations and cortical surfaces directly in native diffusion space \cite{Zhang2021DDSeg,Zhang2024DDParcel,Li2026DDSurfer}, avoiding the need for T1w-to-dMRI cross-modality registration.

\noindent\textbf{Downstream analyses focus.} Existing packages differ in their focus within the dMRI analysis workflow. Some tools focus on specific stages; for example, QSIPrep targets dMRI preprocessing, TRACULA focuses on fibre-bundle identification and quantification, whereas QSIRecon and TractoFlow integrate dMRI preprocessing and emphasise downstream tractography workflows. Other packages provide specialised tools for specific algorithms, such as NODDI modelling in the NODDI Toolbox \cite{Zhang2012NODDI} and mean kurtosis curve analysis using the MK-Curve GitHub repository \cite{Zhang2019MKCurve}. General-purpose platforms, such as MRtrix3, FMRIB's Diffusion Toolbox (FDT) \cite{Jenkinson2012FSL}, DIPY, DSI Studio \cite{Yeh2025DSIStudio}, ExploreDTI \cite{Leemans2009ExploreDTI} and SlicerDMRI \cite{Zhang2020SlicerDMRI,Norton2017SlicerDMRI}, offer complementary capabilities for diffusion modelling and tractography analyses. SlicerDSpace integrates multi-model voxelwise microstructure (including DTI, DKI, FW, NODDI and MK-Curve), multi-route whole-brain tractography (including DTI, UKF, SAF and iFOD2/ACT), superficial and deep white-matter bundle identification (including WMQL, WMA and TractCloud), and streamline-count or SIFT2-weighted structural connectome construction within a single coordinated workflow.

\noindent\textbf{Interfaces and workflow integration.} Finally, these tools differ in their execution and quality-control interfaces. QSIPrep and QSIRecon execute via command-line interfaces, while TractoFlow organises processing through Nextflow \cite{DiTommaso2017Nextflow}. MRtrix3, FSL FDT, DSI Studio and ExploreDTI offer dedicated graphical interfaces for selected analysis and visualisation tasks, whereas DIPY and the NODDI MATLAB Toolbox primarily target script-based execution, and SlicerDMRI provides interactive modules inside 3D Slicer \cite{Fedorov2012Slicer}. Building on the 3D Slicer ecosystem, SlicerDSpace combines interactive 3D visualisation and stage-wise quality-control checkpoints with automated dependency validation, caching, provenance logging and resource-aware cohort scheduling across both graphical and command-line interfaces.

\input{tables/table1_comparison.tex}

\section{Methods}

\subsection{Workflow Overview and Design}

\begin{figure}[!htbp]
  \centering
  \includegraphics[width=\textwidth]{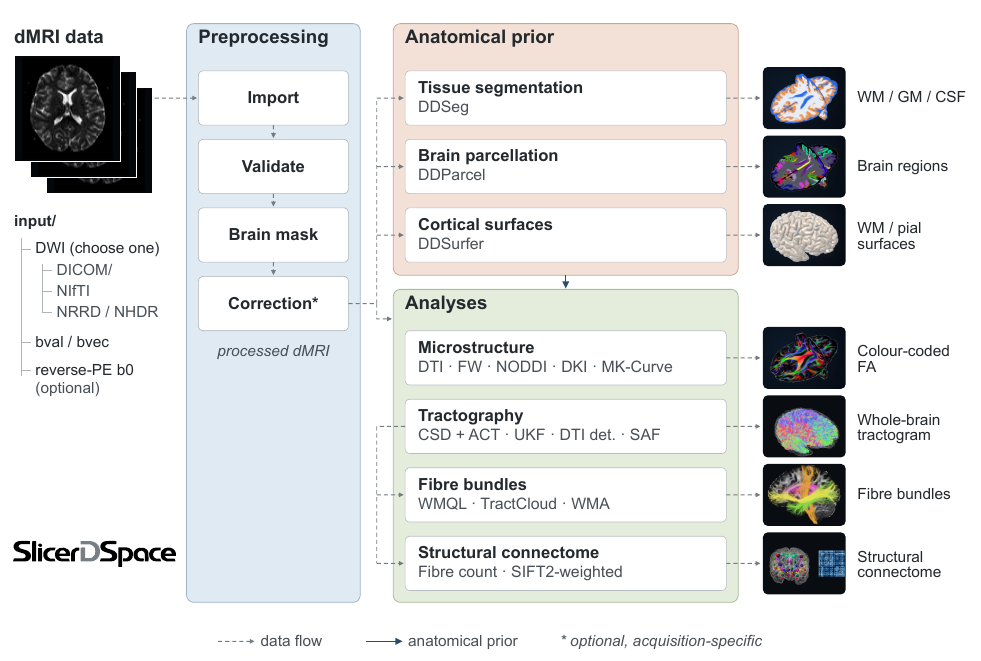}
  \caption{\textbf{SlicerDSpace workflow.} Input data import and preprocessing prepare the raw diffusion dataset. DDSeg, DDParcel and DDSurfer reconstruct tissue labels, brain regions and cortical surfaces from the processed dMRI data. These anatomical priors (solid arrows) guide the downstream microstructure, tractography, fibre-bundle and connectome analyses. \textit{Abbreviations}: WM/GM/CSF, white matter/grey matter/cerebrospinal fluid; FW, free water; FA, fractional anisotropy; CSD/ACT, constrained spherical deconvolution/anatomically constrained tractography; UKF, unscented Kalman filter; SAF, short association fibres.}
  \label{fig:1}
\end{figure}

Building on the methodological and software developments described above, we organise SlicerDSpace into an end-to-end modular workflow (Fig.~\ref{fig:1}). The workflow begins with dMRI data import and preparation, followed by preprocessing including brain masking, denoising and distortion correction when required. Next, DDSeg, DDParcel and DDSurfer reconstruct tissue segmentations, anatomical parcellations and cortical surfaces from dMRI data. The subsequent stages include microstructural modelling, whole-brain and superficial fibre tractography, fibre bundle identification and structural connectome construction, concluding with result review and archiving.

\noindent\textbf{Route selection and dependencies.} SlicerDSpace can be executed either as an end-to-end pipeline or as selected analytical routes (representative outputs in Fig.~\ref{fig:results_overview}; analysis tasks, key toolkits and functional descriptions across the six analytical stages in Table~\ref{tab:2}). Downstream stages should be configured together with their required upstream priors: regional microstructural quantification and connectome construction require DDParcel parcellations; CSD/ACT tractography requires DDSeg tissue probability maps; surface-guided SAF filtering requires both DDSurfer cortical surfaces and CSD fibre orientation distributions; WMQL bundle extraction requires a whole-brain tractogram together with DDParcel labels; whereas WMA and TractCloud extract white-matter bundles directly from whole-brain tractograms using atlas priors.

\noindent\textbf{Input preparation and preprocessing strategy.} Input datasets must provide whole-brain dMRI coverage, matching $b$-value and $b$-vector tables, and at least one $b = 0\text{ s/mm}^2$ baseline volume. Unsuitable acquisitions with severe motion, slice dropouts, or incomplete brain coverage should be remediated or excluded. Whether built-in preprocessing is enabled depends on the input data: for preprocessed datasets, import the processed DWI together with its motion-rotated gradient table and bypass the built-in preprocessing stage to avoid redundant interpolation; for unpreprocessed acquisitions, our built-in preprocessing workflow performs brain masking via CNN-Diffusion-MRIBrain-Segmentation (or uses a user-supplied mask), thermal-noise and Gibbs-ringing suppression via DIPY (MP-PCA), and eddy-current and head-motion correction with $b$-vector rotation via FSL \texttt{eddy}, additionally running FSL \texttt{topup} to correct EPI susceptibility distortions whenever reverse-phase-encoded $b = 0$ volumes are available.

\input{tables/table2_modules.tex}

\subsection{Integrated Methods and Python Implementations}
\label{sec:impl}

\subsubsection{Reimplementations in Python and PyTorch}

\noindent\textbf{DDSeg.}
We reimplement the originally MATLAB-based DDSeg tissue-segmentation method \cite{Zhang2021DDSeg} in PyTorch, converting the network architecture, VRAM-adaptive CPU/CUDA inference routines and pretrained weights into TorchScript format (\url{https://github.com/NeuroDMRI/DDSeg-Torch}). From five DTI-derived input channels, the network predicts axial, coronal and sagittal tissue probabilities that are fused on the native diffusion grid; cross-framework verification confirms layer mapping, input normalisation, view fusion, probability-to-label consistency and output checksum reproducibility.

\noindent\textbf{CNN-\hspace{0pt}Diffusion-\hspace{0pt}MRIBrain-\hspace{0pt}Segmentation.}
We reimplement the originally TensorFlow-based CNN-\hspace{0pt}Diffusion-\hspace{0pt}MRIBrain-\hspace{0pt}Segmentation brain-masking model \cite{Palanivelu2020PNLCNN,CetinKarayumak2024ABCD} in PyTorch using converted pretrained CompNet weights (\url{https://github.com/ChengjinLii/PNLBrainMask-Torch}), preserving the original signal normalisation, tri-planar view ordering and probability fusion alongside ANTs registration and native-grid morphological cleanup. Paired cross-framework evaluations yield a maximum absolute probability difference below $4.5\times10^{-5}$ and identical binary brain masks.

\noindent\textbf{MK-Curve.}
We reimplement the originally MATLAB-based MK-Curve method \cite{Zhang2019MKCurve} in Python with optional PyTorch CUDA acceleration for weighted kurtosis fitting, synthetic-$b=0$ curve evaluation and abnormal-signal correction (\url{https://github.com/ChengjinLii/MKCurve-Py}), exporting both uncorrected and corrected parameter maps alongside fit residuals and validity masks. Direct numerical comparisons against the original MATLAB routines executed in GNU Octave yield maximum absolute parameter-map differences below $1.7\times10^{-8}$ on a real-signal ROI and $2.6\times10^{-7}$ on synthetic multi-shell signals.

\noindent\textbf{SAF.}
We reimplement the originally MATLAB-based surface-guided short association fibre (SAF) framework \cite{Shastin2022SAF} in Python with spatial-hash ray--triangle acceleration for co-registered diffusion-native surfaces and tractograms (\url{https://github.com/ChengjinLii/SAF-Py}), retaining its endpoint, hemisphere, length and surface-crossing criteria verified against GNU Octave reference runs and analytic test geometries.

\subsubsection{Native Adaptations and Custom Workflow Implementations}

\noindent\textbf{Diffusion-native ACT priors.}
For anatomically constrained tractography (ACT) \cite{Smith2012ACT,Tournier2019MRtrix3}, SlicerDSpace constructs diffusion-native priors by normalising DDSeg WM, GM and CSF probabilities within the brain foreground and combining them with nearest-neighbour-resampled DDParcel labels in world coordinates. Specifically, the non-CSF fraction within deep GM labels is assigned to subcortical GM, ventricular labels to CSF, and cerebellar WM, brainstem and ventral diencephalon labels to WM, yielding a five-tissue-type (5TT) volume validated with MRtrix3 \texttt{5ttcheck} before deriving the GM--WM interface seeding mask via \texttt{5tt2gmwmi}.

\noindent\textbf{Interstitial free-water (iFW) derivation.}
SlicerDSpace implements a native interstitial free-water workflow that adapts the $T_2$-correction and CSF-subtraction formulation of Cho et al.~\cite{Cho2024iFW} using the DIPY \texttt{FreeWaterTensorModel} signal-fraction fit \cite{Pasternak2009FreeWater,Garyfallidis2014DIPY} ($f$, rather than re-running the original MATLAB estimator). It converts $f$ into a $T_2$-corrected volume fraction $v=fC_T/[C_C(1-f)+fC_T]$, with $C_T=\exp(-\mathrm{TE}/T_{2,\mathrm{GM}})$ and $C_C=\exp(-\mathrm{TE}/T_{2,\mathrm{CSF}})$, using fixed literature relaxation constants ($T_{2,\mathrm{GM}}=95$~ms and $T_{2,\mathrm{CSF}}=1{,}500$~ms from Cho et al.~\cite{Cho2024iFW}, rather than measured $T_2$ maps) together with the dataset acquisition echo time $\mathrm{TE}$ read from the DWI JSON sidecar (\texttt{EchoTime}) or user override ($\mathrm{TE}=89.5$~ms for the HCP 3~T example in Fig.~\ref{fig:regional_apps}). Within the diffusion brain mask, the aligned DDSeg CSF probability $\mathrm{CSF}_v$ is subtracted and negative values are clipped to zero, $\mathrm{iFW}=\max(v-\mathrm{CSF}_v,0)$ (with $\mathrm{iFW}=0$ outside the mask), before aggregating regional statistics across in-mask DDParcel labels.

\noindent\textbf{Joint regional microstructure and cortical morphology.}
SlicerDSpace provides a native multimodal cortical profiling workflow \cite{Fukutomi2018CorticalNODDI} that pairs volumetric DDParcel microstructural summaries (such as NODDI NDI) with homologous diffusion-native cortical annotations and vertex-wise cortical thickness reconstructed by DDSurfer, exporting unified regional feature tables for downstream cohort analyses.

\noindent\textbf{Native surface post-processing and external estimator integration.}
Optional cortical surface post-processing adapts FreeSurfer C++ utilities \cite{Fischl2012FreeSurfer,Fischl2000CorticalThickness,Fischl1999Inflation,Fischl1999SphericalReg} to operate directly on DDSurfer-reconstructed diffusion-space meshes for vertex-wise thickness estimation and Desikan--Killiany or Destrieux parcellation transfer \cite{Desikan2006DKAtlas,Destrieux2010Atlas}. For standard microstructural and tract-level modelling, SlicerDSpace provides native workflow adapters around DIPY \cite{Garyfallidis2014DIPY,Pasternak2009FreeWater} (preprocessing, DTI, free-water and DKI), AMICO \cite{Daducci2015AMICO} (NODDI), MRtrix3 \cite{Tournier2019MRtrix3} (CSD/ACT/SIFT2 and connectome generation), CPU/CUDA-accelerated UKFTractography \cite{Malcolm2010UKF} (\url{https://github.com/NeuroDMRI/ukftractography_gpu}), and WMQL \cite{Wassermann2016WMQL}, CPU/CUDA-accelerated WMA \cite{Zhang2018ORGAtlas} (\url{https://github.com/NeuroDMRI/whitematteranalysis_gpu}) and TractCloud \cite{Xue2023TractCloud} under unified coordinate validation, intermediate-product caching and automated quality-control logging.

\subsection{Automated Quality Control and Output Handling}
\label{sec:qc}

Each stage writes a machine-readable JSON receipt and automated quality-control (QC) summary alongside 3D Slicer scenes for visual inspection of mask boundaries, principal eigenvector orientations, cortical meshes and tract geometry (representative criteria in Section~\ref{sec:results_outputs}). Upstream brain masks and anatomical priors should be verified before launching dependent microstructure, tractography, or connectome stages. SlicerDSpace records structured metrics, threshold flags and input/output hashes in machine-readable manifests to gate downstream execution.

\noindent\textbf{Inputs, masks and anatomical priors.}
Input checks confirm that DWI volume counts match the $b$-value and $b$-vector tables, gradient directions are finite and unit-normalised, and brain masks are binary, nonempty and aligned with the diffusion grid with a plausible mask-to-FOV ratio. During preprocessing, motion and eddy-current transforms are checked for finiteness and non-singularity before rotating gradient tables. For anatomical priors, DDSeg checks verify bounded tissue probabilities ($\mathrm{WM}+\mathrm{GM}+\mathrm{CSF}\le 1$) and label consistency, while cross-module white-matter overlap between DDSeg and DDParcel is quantified via the Dice coefficient to gate ACT 5TT and GM--WM interface construction.

\noindent\textbf{Microstructure, tractography and connectivity.}
For microstructural models (DTI, free-water, NODDI, DKI and MK-Curve) \cite{Garyfallidis2014DIPY,Daducci2015AMICO}, automated checks evaluate fitting residuals (RMSE and normalised RMSE) and construct voxel-level tissue-validity masks requiring finite parameters, positive eigenvalues and physiological metric bounds (such as $\mathrm{FA}\in[0,1]$ and bounded free-water fractions); downstream regional summaries aggregate only valid in-mask voxels. For tractography, bundle extraction and connectomes, SlicerDSpace verifies decoded streamline counts, finite vertex coordinates, configured length bounds, SAF surface-correspondence criteria and minimum bundle streamline counts (default: 20 streamlines), while confirming SIFT2 weight alignment and connectome matrix dimensions and symmetry. Any failed upstream check blocks dependent stages and cache reuse while isolating flagged outputs for visual review in 3D Slicer.

\subsection{Software Implementation, Interfaces and Requirements}
\label{sec:software}

\begin{figure}[!htbp]
  \centering
  \includegraphics[width=0.92\textwidth]{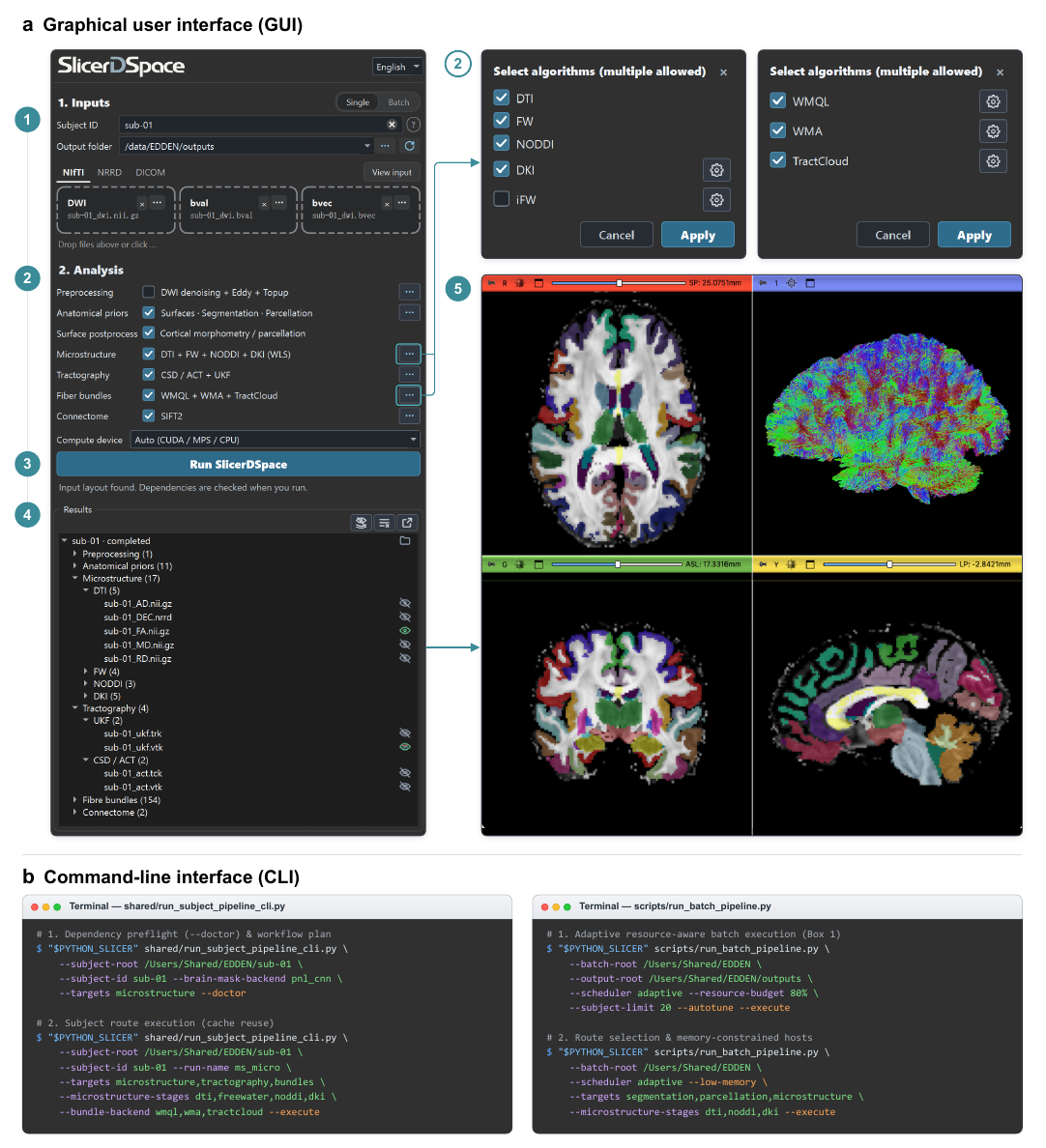}
  \caption{\textbf{SlicerDSpace interfaces and workflow execution.} \textbf{a}, Graphical user interface (GUI) for input configuration, route selection, workflow execution, quality-control review and interactive 3D visualisation. \textbf{b}, Command-line interface (CLI) supporting single-subject analysis and resource-aware multi-subject batch processing.}
  \label{fig:interfaces}
\end{figure}

\noindent\textbf{Software and interfaces.}
SlicerDSpace is based on 3D Slicer (v5.10.0) \cite{Fedorov2012Slicer} on Linux (x86\_64), Windows (x86\_64) and Apple Silicon macOS (arm64), and is installed using platform-specific installers downloaded from the project website (\url{https://neurodmri.github.io/SlicerDSpace}). The installer automatically fetches and configures the required runtime environment, pretrained model weights, graphical user interface (GUI) and command-line interface (CLI) (Fig.~\ref{fig:interfaces}), without requiring separate Slicer extension installations. For multi-subject studies, we recommend first processing and visually inspecting one representative subject in the 3D Slicer GUI to confirm acquisition-appropriate parameters, and then executing the remaining cohort through the CLI batch scheduler.

Core diffusion tensor estimation uses the built-in Teem library in 3D Slicer. Integrated analysis workflows combine SlicerDMRI and UKF\allowbreak Tractography \cite{Zhang2020SlicerDMRI,Malcolm2010UKF}, DIPY \cite{Garyfallidis2014DIPY}, AMICO \cite{Daducci2015AMICO}, MRtrix3 \cite{Tournier2019MRtrix3}, FSL \cite{Smith2004FSL}, WMQL \cite{Wassermann2016WMQL}, WhiteMatterAnalysis \cite{ODonnell2007WMA,ODonnell2012WMAReg}, TractCloud \cite{Xue2023TractCloud,Xue2023SupWMA} and FreeSurfer surface-processing components \cite{Fischl2012FreeSurfer} as summarised in Table~\ref{tab:2}. Optional FreeSurfer-based surface post-processing requires a free, user-specific licence, which can be configured once through the SlicerDSpace interface; its resulting morphometric maps and cortical parcellations display natively inside the SlicerDSpace \textit{Results} tree without requiring a separate FreeSurfer visualisation extension.

\noindent\textbf{Model weights and atlases.}
Pretrained weights for DDSeg, DDParcel and DDSurfer \cite{Zhang2021DDSeg,Zhang2024DDParcel,Li2026DDSurfer}, together with brain-masking and TractCloud weights and the required registration and cortical surface templates, are configured automatically during installation. Large white-matter tractography atlases for WMA---ORG \cite{Zhang2018ORGAtlas}, East--West \cite{Li2024CrossPopAtlas} and NABA \cite{Zhang2026NeonateAdultAtlas}---are provided as optional atlas packs that can be installed directly within 3D Slicer when WMA is used.

\noindent\textbf{Computing hardware.}
SlicerDSpace has modest baseline hardware requirements and runs on a standard 64-bit multi-core desktop or laptop computer (minimum 4--8 CPU cores, 16~GB of RAM and $\ge$50~GB of free SSD storage, plus an OpenGL-capable display for interactive visualisation), automatically scaling slice batches, voxel slabs and worker concurrency to fit available memory. All analysis routes support CPU execution; however, a compatible GPU---an NVIDIA CUDA GPU ($\ge$8~GB VRAM recommended) on Linux (x86\_64) or Windows (x86\_64), or Apple Silicon Metal (\texttt{MPS}) on macOS (arm64)---is recommended to substantially accelerate deep-learning inference and GPU-enabled processing stages.

\subsection{Computation-Preserving Optimisations}
\label{sec:opt_methods}

To reduce single-subject latency across workstation GPUs, Apple Silicon Metal (\texttt{MPS}) GPUs and modest CPU hardware without altering mathematical formulations or user-selected hyperparameters, SlicerDSpace replaces naïve Python/VTK loops and redundant solver initialisations with vectorised CPU routines, cached matrix factorisations, batched PyTorch/cuSOLVER and Triton CUDA kernels, and hardware-adaptive memory chunking across all 22 analytical tasks in the six workflow groups (baseline-versus-optimised runtimes in Fig.~\ref{fig:runtime_opt}). PyTorch deep-learning stages support NVIDIA CUDA, Apple Silicon Metal (\texttt{MPS}, with \texttt{PYTORCH\_ENABLE\_MPS\_FALLBACK=1} for individual unsupported 3D operators) and CPU execution, while compressed \texttt{.nii.gz} volumes combine fast streamed gzip decoding with a checksum-verified uncompressed NIfTI stage cache reused across downstream stages to avoid repeated single-core decompression.

For preprocessing and anatomical priors, NIfTI import validates voxel slabs in a single sequential gzip pass with fast deflate output, while CNN-Diffusion-MRIBrain-Segmentation overlaps CompNet weight preloading with ANTs registration and evaluates static slice batches with empty-slice deduplication. DIPY MP-PCA denoising and Gibbs-ringing removal replace voxelwise loops with patch vectorisation and batched CUDA eigenvalue thresholding and 2D FFT shifts, fused in RAM ahead of multi-threaded FSL \texttt{topup} and \texttt{eddy}. In DDSeg \cite{Zhang2021DDSeg} and DDParcel \cite{Zhang2024DDParcel}, inference executes under \texttt{torch.inference\_mode()} with VRAM-scaled batching, zero-copy thick-slice views, background-slice caching, sagittal look-up tables and bounding-box connected-component cleanup, whereas DDSurfer \cite{Li2026DDSurfer} packs all 18 conformal channels for single-pass interpolation, reuses mesh correspondence across multi-frame surface mapping and schedules independent intra-hemisphere FreeSurfer morphometry stages concurrently.

For microstructural modelling, Teem DTI estimation \cite{Basser1994DTI,Fedorov2012Slicer} restricts WLS fitting and $3\times3$ frame rotations to active foreground voxels. In free-water fitting \cite{Pasternak2009FreeWater,Garyfallidis2014DIPY}, AMICO NODDI \cite{Daducci2015AMICO}, DKI and MK-Curve \cite{Zhang2019MKCurve}, shared acquisition attenuation matrices, batched multi-threaded and CUDA FP64 active-set Lawson--Hanson QP dictionary solvers, precomputed kurtosis design bases and QR factorisations, coarse-to-fine synthetic-$b_0$ bracketing, analytical $3\times3$ eigensolvers and batched double-precision CUDA Cholesky and Gauss--Newton solvers accelerate voxelwise estimation alongside single-decode memory-mapped dMRI access.

For tractography, fibre bundles and connectomes, DTI tracking uses active-mask multi-threaded analytical eigendecomposition; UKFTractography pairs bounded-memory uncompressed slab staging and single-parse flat-buffer QC/TRK export with optional CUDA-kernel multi-tensor filtering (\texttt{ukf-gpu}, \url{https://github.com/NeuroDMRI/ukftractography_gpu}); MRtrix3 CSD/ACT avoids compressed intermediate round-trips via uncompressed staging, single-parse flat-buffer QC/TRK export and concurrent post-tracking SIFT2 and format conversion; surface-guided SAF filtering \cite{Shastin2022SAF} replaces per-streamline VTK locator queries with spatial-hash ray--triangle intersection; WMQL \cite{Wassermann2016WMQL} and TractCloud \cite{Xue2023TractCloud} combine flat CSR crossing-histogram spatial indexing or vectorised polyline resampling and GPU-resident cuDNN batching with parallel binary export; WhiteMatterAnalysis \cite{Zhang2018ORGAtlas} fuses bulk VTK geometry handling and input reuse with vectorised CPU routines and Triton/PyTorch CUDA kernels; and connectome construction uses batched \texttt{cKDTree} radial endpoint assignment with \texttt{reduceat} scalar aggregation. SlicerDSpace dynamically scales GPU batches and voxel slabs to available VRAM and RAM with automatic OOM chunk halving and CPU fallback.

\subsection{Resource-Aware Scheduling for Multi-Subject Cohort Processing}
\label{sec:cohort_methods}

Large-scale neuroimaging studies require consistent, reproducible processing of dMRI data across participants or time points \cite{Cieslak2021QSIPrep,Theaud2020TractoFlow}. Because pipeline stages vary widely in their CPU, GPU, memory and I/O demands---ranging from single-thread exports and GPU inference to multi-threaded spherical deconvolution and microstructural fitting---serial execution or fixed participant-level concurrency can either underutilise hardware during lightweight stages or oversubscribe memory and threads during compute-intensive stages.

To improve multi-subject throughput without resource contention, SlicerDSpace draws on established workflow-management and high-performance computing scheduling principles \cite{Gorgolewski2011Nipype,Koster2012Snakemake,Mualem2001Backfilling,DiTommaso2017Nextflow} to provide adaptive, resource-aware cohort scheduling (\texttt{--scheduler adaptive}). Rather than running a fixed number of subjects in parallel, the scheduler coordinates individual pipeline stages across subjects within a shared CPU and RAM reservation budget (default: 80\% of available host capacity) combined with GPU-stage and I/O admission control (default: 1 concurrent GPU stage via \texttt{--batch-gpu-slots}), pairing lightweight and compute-intensive tasks while bounding CPU thread allocations across concurrent stages (Fig.~\ref{fig:cohort_sched}a). Each subject process retains independent task-dependency and cache checks, writes all generated files to an isolated output directory without modifying the source batch directory, and dynamically refines stage resource reservations from observed runtime and memory usage during execution. By default, if a participant run fails, active participants finish and new launches stop unless configured to continue on error.

\section{Experiments and Results}

\subsection{Datasets}

SlicerDSpace accepts human dMRI data in DICOM, NIfTI, or NRRD/NHDR format, accompanied by matched diffusion-gradient tables ($b$-values and $b$-vectors). Representative demonstrations and evaluations use de-identified human dMRI datasets from the WU-Minn HCP Young Adult study (\url{https://www.humanconnectome.org/study/hcp-young-adult}) and the publicly available EDDEN dataset (OpenNeuro ds004666, version 1.0.8; \url{https://doi.org/10.18112/openneuro.ds004666.v1.0.8}) \cite{ManzanoPatron2024Denoising,ManzanoPatron2026EDDEN}.

\subsection{Representative End-to-End Outputs}
\label{sec:results_outputs}

\begin{figure}[!htbp]
  \centering
  \includegraphics[width=0.95\textwidth,height=0.77\textheight,keepaspectratio]{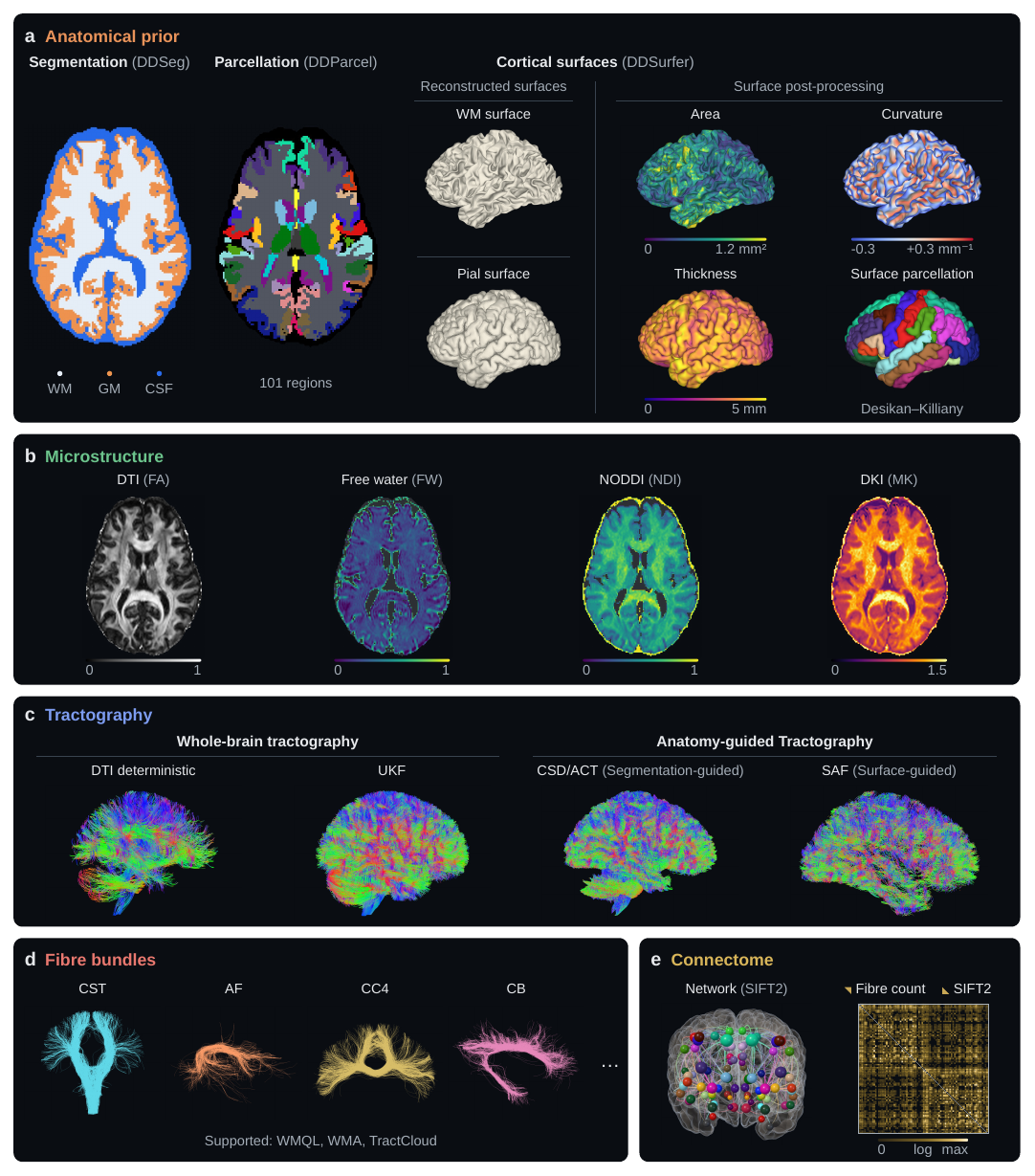}
  \caption{\textbf{Representative outputs from SlicerDSpace.} \textbf{a}, Anatomical priors obtained using DDSeg, DDParcel, and DDSurfer. \textbf{b}, Estimation of diffusion microstructural maps. \textbf{c}, Fibre tracking using standard and anatomy-guided algorithms. \textbf{d}, Identification of representative white matter fibre bundles. \textbf{e}, Reconstruction of structural connectome. \textit{Abbreviations}: WM/GM/CSF, white matter/grey matter/cerebrospinal fluid; DTI, diffusion tensor imaging; FA, fractional anisotropy; FW, free water; NODDI, neurite orientation dispersion and density imaging; NDI, neurite density index; DKI, diffusion kurtosis imaging; MK, mean kurtosis; UKF, unscented Kalman filter; CSD/ACT, constrained spherical deconvolution/anatomically constrained tractography; SAF, short association fibres; CST, corticospinal tract; AF, arcuate fasciculus; CC4, corpus callosum subdivision 4; CB, cingulum bundle; WMQL, white matter query language; WMA, WhiteMatterAnalysis; SIFT2, spherical-deconvolution informed filtering of tractograms 2.}
  \label{fig:results_overview}
\end{figure}

Executing SlicerDSpace produces standardised native-space volumes, quantitative microstructural maps, cortical surface models, white-matter tractograms, anatomical fibre bundles, structural connectivity matrices and machine-readable quality-control receipts organised across the six analytical stages summarised in Table~\ref{tab:2} (representative visual outputs from a single HCP subject in Fig.~\ref{fig:results_overview}).

\subsubsection{Preprocessing}

\noindent\textbf{DWI import and conversion.} Importing DICOM, NIfTI or NRRD datasets via \texttt{dcm2niix} or \texttt{DWIConvert} generates a standardised NIfTI DWI volume accompanied by validated $b$-value and $b$-vector tables and an acquisition metadata summary confirming series completeness, gradient count and RAS/LPS axis orientation \cite{Li2016dcm2niix,Norton2017SlicerDMRI}.

\noindent\textbf{Brain masking.} Brain extraction using CNN-Diffusion-MRIBrain-Segmentation---or validation of an externally supplied mask---produces a binary intracranial brain mask aligned to the native $b_0$ baseline volume \cite{Palanivelu2020PNLCNN,CetinKarayumak2024ABCD}. In 2D slice overlays, an accurate mask encloses the entire cortex, brainstem and cerebellum without cortical clipping or extracranial skull/eyeball leakage.

\noindent\textbf{DWI denoising.} Thermal-noise suppression via DIPY (MP-PCA) produces a denoised 4D DWI volume and a spatial noise-residual map \cite{Garyfallidis2014DIPY,Veraart2016MPPCA}. Successful denoising improves high-$b$-value parenchymal SNR while yielding a spatially uniform residual map devoid of anatomical brain contours.

\noindent\textbf{Eddy-current/motion and EPI distortion correction.} Running FSL (\texttt{eddy} and \texttt{topup}) correction outputs susceptibility-, eddy-current- and motion-corrected 4D DWI volumes, motion-rotated $b$-vectors, and framewise displacement and outlier-replacement reports \cite{Smith2004FSL,Andersson2003Topup,Andersson2016Eddy}.

\subsubsection{Anatomical Priors}

\noindent\textbf{Tissue segmentation.} Direct native-space tissue segmentation via DDSeg generates discrete three-class label maps and continuous probability maps for white matter (WM), grey matter (GM) and cerebrospinal fluid (CSF) \cite{Zhang2021DDSeg} (Fig.~\ref{fig:results_overview}a), providing accurate GM--WM interface priors and five-tissue-type (5TT) constraints without T1w registration.

\noindent\textbf{Brain parcellation.} Whole-brain parcellation via DDParcel produces a 101-region volumetric label map in native diffusion space, comprising 68 Desikan--Killiany cortical parcels and 33 subcortical and cerebellar structures \cite{Zhang2024DDParcel,Desikan2006DKAtlas} (Fig.~\ref{fig:results_overview}a), together with a region lookup table verifying complete bilateral parcel coverage.

\noindent\textbf{Cortical surface reconstruction.} Native-space surface reconstruction via DDSurfer generates topologically valid bilateral white-matter and pial triangular meshes directly aligned with the diffusion volume \cite{Li2026DDSurfer} (Fig.~\ref{fig:results_overview}a), avoiding EPI-to-T1w ribbon misalignment across high-susceptibility frontal and temporal cortices.

\noindent\textbf{Surface morphometry.} Optional cortical surface post-processing via FreeSurfer tools produces vertex-wise morphometric maps (cortical thickness, mean curvature, sulcal depth and vertex area), inflated and spherical meshes, spherical registration fields, and Desikan--Killiany and Destrieux surface parcellation annotations with regional morphometric summary tables \cite{Fischl2000CorticalThickness,Fischl1999Inflation,Fischl1999SphericalReg,Desikan2006DKAtlas,Destrieux2010Atlas} (Fig.~\ref{fig:results_overview}a).

\subsubsection{Microstructure}

\noindent\textbf{Diffusion tensor fitting.} Tensor estimation via the Teem library in 3D Slicer outputs voxelwise fractional anisotropy (FA), mean diffusivity (MD), axial diffusivity (AD), radial diffusivity (RD), the three eigenvalue maps, tensor trace and principal eigenvector fields \cite{Fedorov2012Slicer} (Fig.~\ref{fig:results_overview}b), exhibiting elevated FA ($>0.6$) and coherent eigenvector orientations along major white-matter tracts.

\noindent\textbf{Free-water modelling.} Bi-tensor fitting via DIPY separates extracellular isotropic water from tissue compartments, producing a free-water volume fraction (FW) map, tissue-corrected $\text{FA}_{\text{T}}$ and $\text{MD}_{\text{T}}$ maps, and a tissue-validity mask \cite{Pasternak2009FreeWater,Garyfallidis2014DIPY} (Fig.~\ref{fig:results_overview}b).

\noindent\textbf{Neurite microstructure.} Multi-compartment biophysical modelling via AMICO (NODDI) generates intracellular neurite density index (NDI), orientation dispersion index (ODI) and isotropic volume fraction (IsoVF) maps, accompanied by a tissue-validity mask and root-mean-square error (RMSE) fit-residual maps \cite{Zhang2012NODDI,Daducci2015AMICO} (Fig.~\ref{fig:results_overview}b).

\noindent\textbf{Diffusion kurtosis fitting.} Non-Gaussian kurtosis estimation via DIPY yields mean kurtosis (MK), axial kurtosis (AK), radial kurtosis (RK), kurtosis fractional anisotropy (KFA), mean kurtosis tensor (MKT) and radial tensor kurtosis (RTK) maps alongside fit residuals and validity masks \cite{Jensen2005DKI,Garyfallidis2014DIPY} (Fig.~\ref{fig:results_overview}b).

\noindent\textbf{Kurtosis signal correction.} Signal-stabilised kurtosis processing via MK-Curve outputs original and corrected kurtosis and tensor maps, synthetic-$b_0$ response curves, abnormal-voxel masks and metric-specific validity masks that suppress noise-induced implausible spikes \cite{Zhang2019MKCurve} (Fig.~\ref{fig:results_overview}b). When regional analysis is enabled with DDParcel volumetric labels and DDSurfer surface annotations, supported microstructural scalar maps produce regional microstructural summary tables (recording regional mean, standard deviation, median, interquartile range and valid/excluded voxel counts) and cortical surface projections, as illustrated in Fig.~\ref{fig:regional_apps}.

\subsubsection{Tractography}

\noindent\textbf{DTI tractography.} Single-tensor DTI tracking via DIPY produces a whole-brain streamline tractogram (\texttt{.vtk} or \texttt{.tck}) reconstructing core white-matter pathways along dominant diffusion orientations, together with streamline count and length distribution statistics \cite{Garyfallidis2014DIPY} (Fig.~\ref{fig:results_overview}c).

\noindent\textbf{UKF tractography.} Multi-tensor unscented Kalman filter tracking via \texttt{UKFTractography} generates a whole-brain tractogram that resolves crossing-fibre pathways while storing continuous along-tract tensor and free-water parameters on each streamline point \cite{Malcolm2010UKF} (Fig.~\ref{fig:results_overview}c).

\noindent\textbf{ACT tractography.} Anatomically constrained probabilistic tracking via MRtrix3 (CSD, iFOD2 and ACT) guided by DDSeg tissue priors produces fibre orientation distribution (FOD) volumes, a whole-brain tractogram promoting anatomically plausible streamline termination near the GM--WM interface while reducing CSF traversal, together with optional per-streamline SIFT2 cross-sectional weights \cite{Tournier2007CSD,Jeurissen2014MSMTCSD,Smith2012ACT,Smith2015SIFT2} (Fig.~\ref{fig:results_overview}c and Fig.~\ref{fig:conn_apps}a).

\noindent\textbf{SAF tractography.} Surface-guided tracking and filtering via the SAF package and DDSurfer white/pial meshes isolates superficial U-fibre trajectories connecting adjacent cortical gyri along the grey--white boundary, accompanied by surface-intersection and length-filter diagnostics \cite{Shastin2022SAF,Li2026DDSurfer} (Fig.~\ref{fig:results_overview}c and Fig.~\ref{fig:conn_apps}b).

\subsubsection{Fibre Bundles}

\noindent\textbf{Query-based bundle extraction.} Applying anatomical region-traversal and endpoint queries via WMQL and DDParcel labels extracts rule-defined white-matter bundle files (including optional cerebellar pathway presets) and query-level streamline count summaries \cite{Wassermann2016WMQL} (Fig.~\ref{fig:results_overview}d).

\noindent\textbf{Tractography fibre clustering.} Atlas-based registration and spectral clustering via WhiteMatterAnalysis (WMA) using the ORG, East--West or NABA atlas produces subject-aligned fibre clusters, curated anatomical bundle files and per-bundle sampling and quality-control tables \cite{ODonnell2007WMA,Zhang2018ORGAtlas,Li2024CrossPopAtlas,Zhang2026NeonateAdultAtlas} (Fig.~\ref{fig:results_overview}d).

\noindent\textbf{Fibre bundle identification.} Registration-free point-cloud inference via TractCloud directly classifies native-space streamlines into anatomical white-matter bundles according to its trained bundle segmentation model \cite{Xue2023TractCloud} (Fig.~\ref{fig:results_overview}d).

\subsubsection{Connectome}

\noindent\textbf{Connectome construction.} Mapping streamline endpoints onto the selected DDParcel parcellation hierarchy (such as the 84-node cortical and subcortical network) generates symmetric structural connectivity matrices accompanied by node lookup tables and endpoint-assignment diagnostics \cite{Tournier2019MRtrix3,Yeh2019ConnectomeAssignment} (Fig.~\ref{fig:results_overview}e and Fig.~\ref{fig:conn_apps}a). In SlicerDSpace's connectome interface, streamline-count matrices use MRtrix3 (\texttt{tck2connectome}) or the built-in Python engine, whereas mean/total streamline length and along-tract microstructural scalar matrices (e.g., FA, MD or ODI) are computed by the built-in Python engine.

\noindent\textbf{SIFT2-weighted connectome.} Combining CSD/ACT tractograms with MRtrix3 (\texttt{tcksift2}) cross-sectional streamline weights and aggregating them across DDParcel nodes via \texttt{tck2connectome} produces SIFT2-weighted structural connectivity matrices \cite{Smith2015SIFT2,Tournier2019MRtrix3} (Fig.~\ref{fig:results_overview}e and Fig.~\ref{fig:conn_apps}a). Before downstream graph-theoretic analysis, users should verify finite matrix entries, configured symmetry and zero-diagonal conventions, endpoint-assignment rates and the absence of isolated nodes via the plain-text QC summaries (\texttt{outputs/06\_qc/}), run record (\texttt{outputs/00\_run\_metadata/run\_record.json}) and the GUI \textit{Results} tree.

\subsection{Anatomical-Prior-Guided Regional and Connectivity Examples}
\label{sec:examples}

\begin{figure}[!htbp]
  \centering
  \panelbox{\includegraphics[width=0.95\textwidth]{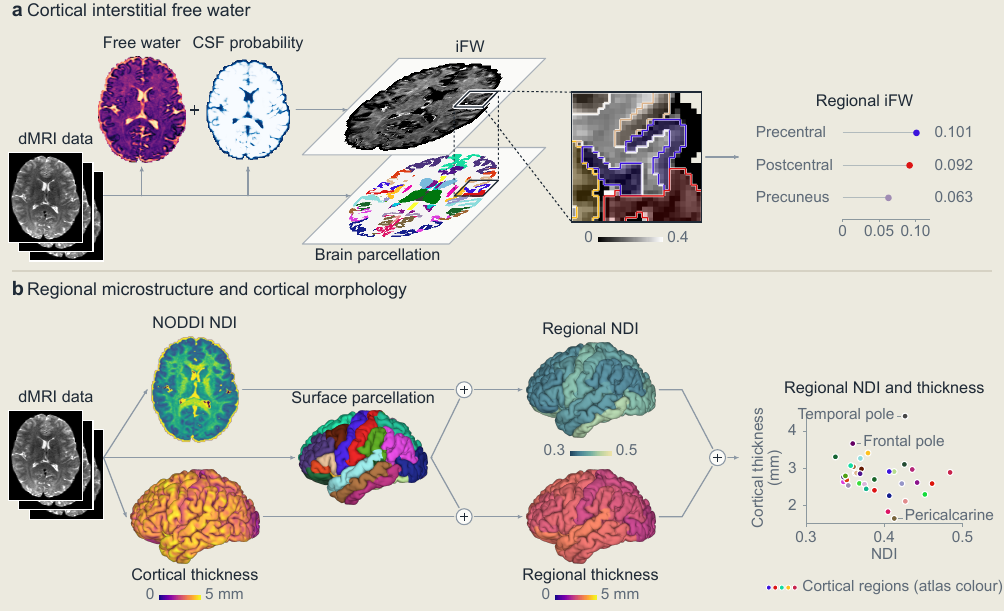}}
  \caption{\textbf{Anatomical priors for regional fluid and neurite analyses.} \textbf{a}, Cortical interstitial free water (iFW) derived by combining FW maps with DDSeg CSF probability maps and summarised across DDParcel cortical regions. \textbf{b}, Joint analysis of regional NODDI neurite density index (NDI) and DDSurfer-derived cortical morphology mapped onto homologous native-space cortical parcellations.}
  \label{fig:regional_apps}
\end{figure}

\noindent\textbf{Regional cortical fluid and neurite analyses.}
CSF partial volume complicates cortical FW measurements. Cho et al.~\cite{Cho2024iFW} combine FW modelling, $T_2$ correction and DDSeg CSF estimates to quantify interstitial free water (iFW) in individuals at clinical high risk for psychosis, finding more widespread baseline cortical iFW elevations than volume reductions, with faster iFW increases and volume loss among those who subsequently develop psychosis. Fig.~\ref{fig:regional_apps}a illustrates how SlicerDSpace combines FW and DDSeg outputs to derive iFW and uses DDParcel to summarise it by brain region, enabling regional group and longitudinal analyses. In addition, dMRI microstructural measures and cortical morphological features characterise complementary aspects of brain tissue structure. Fukutomi et al.~\cite{Fukutomi2018CorticalNODDI} map grey-matter-optimised NODDI measures onto cortical surfaces, revealing regional variation in neurite density and its spatial association with cortical myelin distribution. Fig.~\ref{fig:regional_apps}b shows how SlicerDSpace combines NODDI-derived NDI with DDSurfer-reconstructed cortical surfaces, anatomical parcellations and cortical thickness to extract corresponding regional microstructural and morphological features for subsequent group comparisons and disease-association studies.

\begin{figure}[!htbp]
  \centering
  \panelbox{\includegraphics[width=0.95\textwidth]{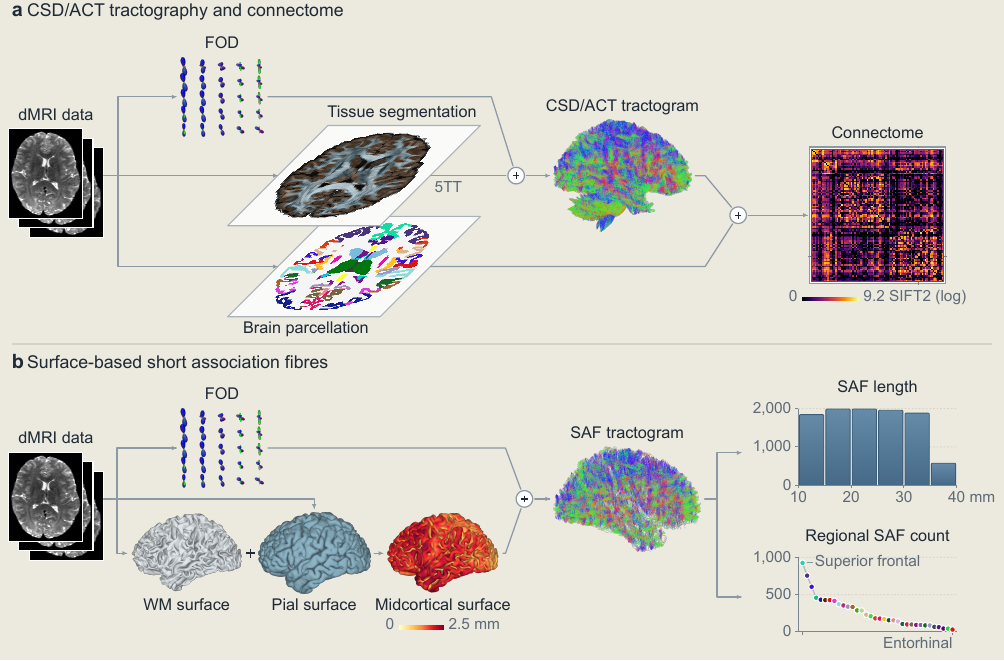}}
  \caption{\textbf{Anatomical-prior-guided tractography and brain connectivity analysis.} \textbf{a}, CSD/ACT tractography guided by DDSeg and DDParcel tissue priors and combined with DDParcel regions to construct a SIFT2-weighted structural connectivity matrix. \textbf{b}, Surface-based short association fibre (SAF) reconstruction guided by DDSurfer white-matter, pial and midcortical surfaces, with resulting length distribution and regional streamline counts.}
  \label{fig:conn_apps}
\end{figure}

\noindent\textbf{Anatomical-prior-guided tractography and brain connectivity analysis.}
Altered white-matter connections can affect communication between brain regions. Lo et al.~\cite{Lo2010ConnectomeAD} use dMRI tractography to construct structural brain networks and find reduced global efficiency in Alzheimer's disease, with network alterations associated with behavioural performance, while Smith et al.~\cite{Smith2012ACT} introduce anatomically constrained tractography (ACT) using tissue information to guide streamline propagation and termination. Fig.~\ref{fig:conn_apps}a shows how SlicerDSpace combines DDSeg and DDParcel anatomical priors for CSD/ACT tracking and uses DDParcel regions as nodes of a structural connectivity matrix. Furthermore, short association fibres (SAF) connect neighbouring cortical regions, and their microstructural features vary with age. Shastin et al.~\cite{Shastin2022SAF} introduce surface-based SAF tracking using cortical geometry to guide short-fibre reconstruction, and Schilling et al.~\cite{Schilling2023SWMAging} analyse 2,711 scans from 1,293 participants and find generally lower superficial white-matter FA and higher diffusivities with increasing age. Fig.~\ref{fig:conn_apps}b illustrates SAF reconstruction and analysis in SlicerDSpace, where the white-matter and pial surfaces derived from DDSurfer guide white-matter surface seeding and constrain geometric surface-intersection and length filtering to isolate superficial short-range fibres, whose streamline counts can be summarised by length or by connected cortical region for subsequent cohort analyses.

\subsection{Cross-Platform Single-Subject Runtime Evaluation}
\label{sec:runtime}

\begin{figure}[!htbp]
  \centering
  \includegraphics[width=\textwidth,height=0.75\textheight,keepaspectratio]{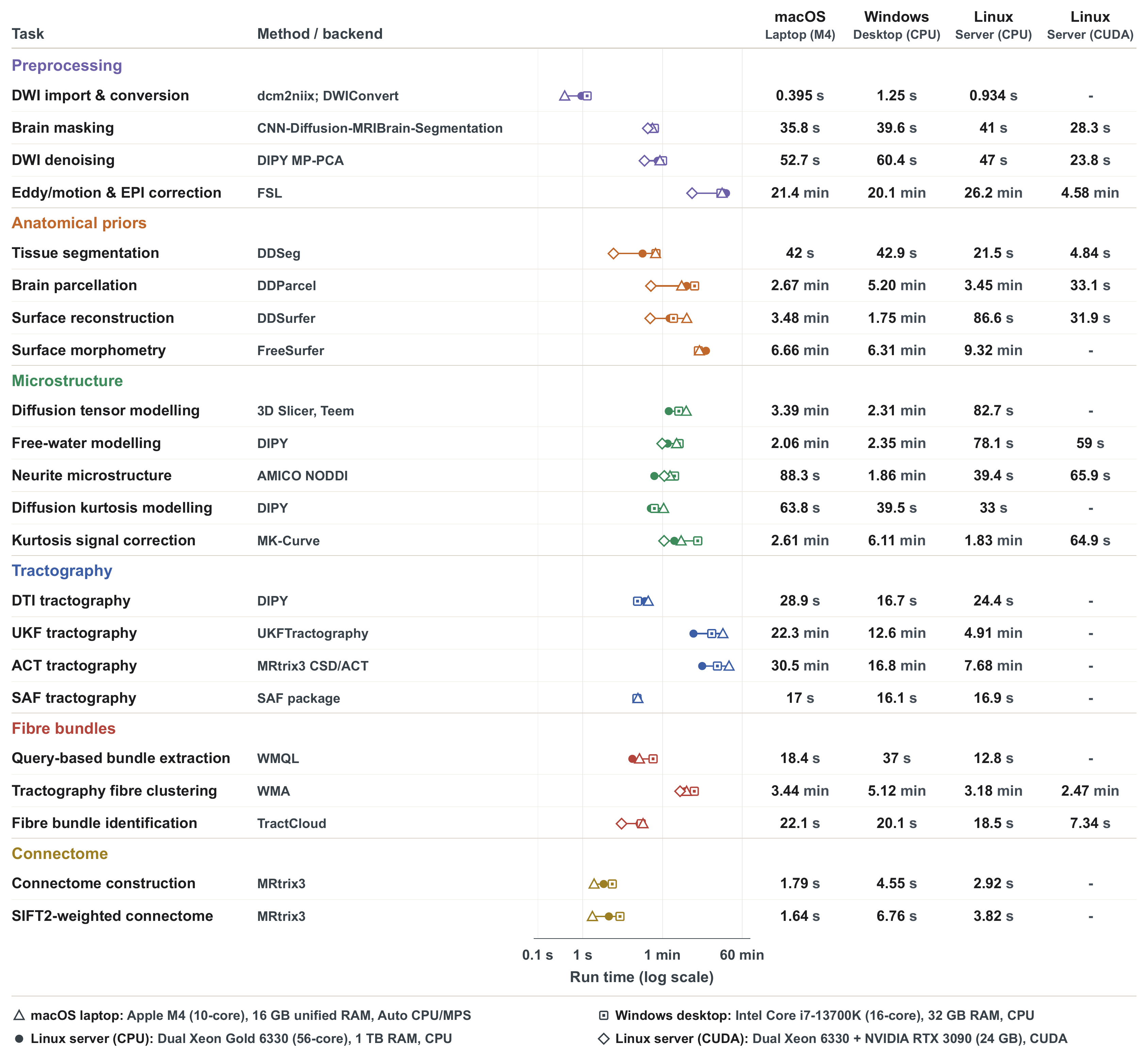}
  \caption{\textbf{Recorded stage runtimes across operating systems and hardware tiers.} Marker shapes denote four representative reference hosts on logarithmic axes: a macOS laptop (triangles; Apple M4, 10-core, 16~GB unified RAM, automatic CPU/MPS), a Windows desktop (framed squares; Intel Core i7-13700K, 16-core, 32~GB RAM, CPU-only), a Linux compute server on CPU (filled circles; dual Intel Xeon Gold 6330, 56-core, 1~TB RAM) and the same Linux server with CUDA acceleration (diamonds; NVIDIA GeForce RTX 3090, 24~GB VRAM); dashes mark routes without a CUDA backend. Row labels follow the task nomenclature of Table~\ref{tab:2} with the corresponding method or software backend. Each entry reports automated module computation time for its recorded input and execution scope (excluding interactive operator review) to help readers estimate expected runtimes on comparable hardware; note that for double-precision (FP64) AMICO NODDI, the 56-core server CPU outperforms consumer-grade RTX 3090 CUDA owing to its reduced FP64 hardware ratio.}
  \label{fig:runtime}
\end{figure}

Total automated execution time depends on the selected analytical routes, input spatial and angular resolution, tractogram density, operating system and hardware tier (processor architecture, core count, available RAM and GPU acceleration) and whether upstream intermediate products are reused from cache. Fig.~\ref{fig:runtime} summarises recorded automated computation times across all 22 tasks in Table~\ref{tab:2}---grouped into preprocessing, anatomical priors, microstructure, tractography, fibre bundles and connectomes---evaluated on four representative hardware tiers spanning three operating systems: a macOS laptop (Apple M4, 10-core, 16~GB unified RAM, automatic CPU/MPS), a Windows desktop (Intel Core i7-13700K, 16-core, 32~GB RAM, CPU-only), a Linux compute server on CPU (dual Intel Xeon Gold 6330, 56-core, 1~TB RAM) and the same Linux server with CUDA GPU acceleration (NVIDIA GeForce RTX 3090, 24~GB VRAM; 11 CUDA-accelerated routes). Across all four platforms, data staging, brain masking, DWI denoising, diffusion-native anatomical priors, microstructural estimation, DTI and SAF tracking, fibre-bundle identification and connectome construction finish within seconds to a few minutes per task, whereas CPU-based FSL \texttt{topup}/\texttt{eddy} distortion correction and multi-tensor UKF or probabilistic CSD/ACT tracking account for the largest share of compute time. On consumer laptops and desktops, SlicerDSpace automatically scales GPU slice batches, axial voxel slabs and worker pools to fit available VRAM and RAM.

Specifically, automated computation times across platforms are summarised by stage as follows:
\begin{itemize}[leftmargin=16pt,itemsep=2pt,topsep=3pt]
  \item \textbf{Data import and preprocessing:} $0.4\text{--}1.3~\text{s}$ for NIfTI import (up to $15~\text{s}$ for DICOM/NRRD), brain masking $28\text{--}41~\text{s}$, DIPY MP-PCA denoising $24~\text{s}$ (CUDA) or $47\text{--}60~\text{s}$ (CPU/M4), and FSL \texttt{topup}/\texttt{eddy} $4.6~\text{min}$ (Linux CUDA), $20\text{--}21~\text{min}$ (Windows desktop / macOS laptop) or $26~\text{min}$ (Linux CPU).
  \item \textbf{Anatomical priors:} $4.8\text{--}33~\text{s}$ per deep-learning model on Linux CUDA (${\sim}1.2~\text{min}$ combined) or $22~\text{s}\text{--}5.2~\text{min}$ per model on CPU/M4 ($5.3\text{--}7.7~\text{min}$ combined), plus $6.3\text{--}9.3~\text{min}$ for bilateral surface post-processing.
  \item \textbf{Microstructural modelling:} $59\text{--}66~\text{s}$ per model on Linux CUDA (on consumer GPUs with reduced FP64 throughput such as the RTX 3090, high-core server CPUs remain faster for FP64-intensive AMICO NODDI), $33~\text{s}\text{--}1.8~\text{min}$ on Linux CPU, $64~\text{s}\text{--}3.4~\text{min}$ on macOS laptop, or $40~\text{s}\text{--}6.1~\text{min}$ on Windows desktop.
  \item \textbf{Whole-brain tractography and SAF:} $16\text{--}29~\text{s}$ for DTI or SAF across all platforms; $4.9\text{--}7.7~\text{min}$ (Linux server CPU), $12.6\text{--}16.8~\text{min}$ (Windows desktop) or $22.3\text{--}30.5~\text{min}$ (macOS laptop) for UKF and CSD/ACT ($10^6$ tracks).
  \item \textbf{Fibre-bundle identification:} $7.3\text{--}37~\text{s}$ for WMQL or TractCloud and $2.5\text{--}5.1~\text{min}$ for WMA across platforms.
  \item \textbf{Structural connectome construction:} $1.6\text{--}6.8~\text{s}$ per matrix across platforms.
\end{itemize}

\subsection{Measured Implementation Optimisations}
\label{sec:opt_results}

\begin{figure}[!htbp]
  \centering
  \includegraphics[width=0.96\textwidth,height=0.77\textheight,keepaspectratio]{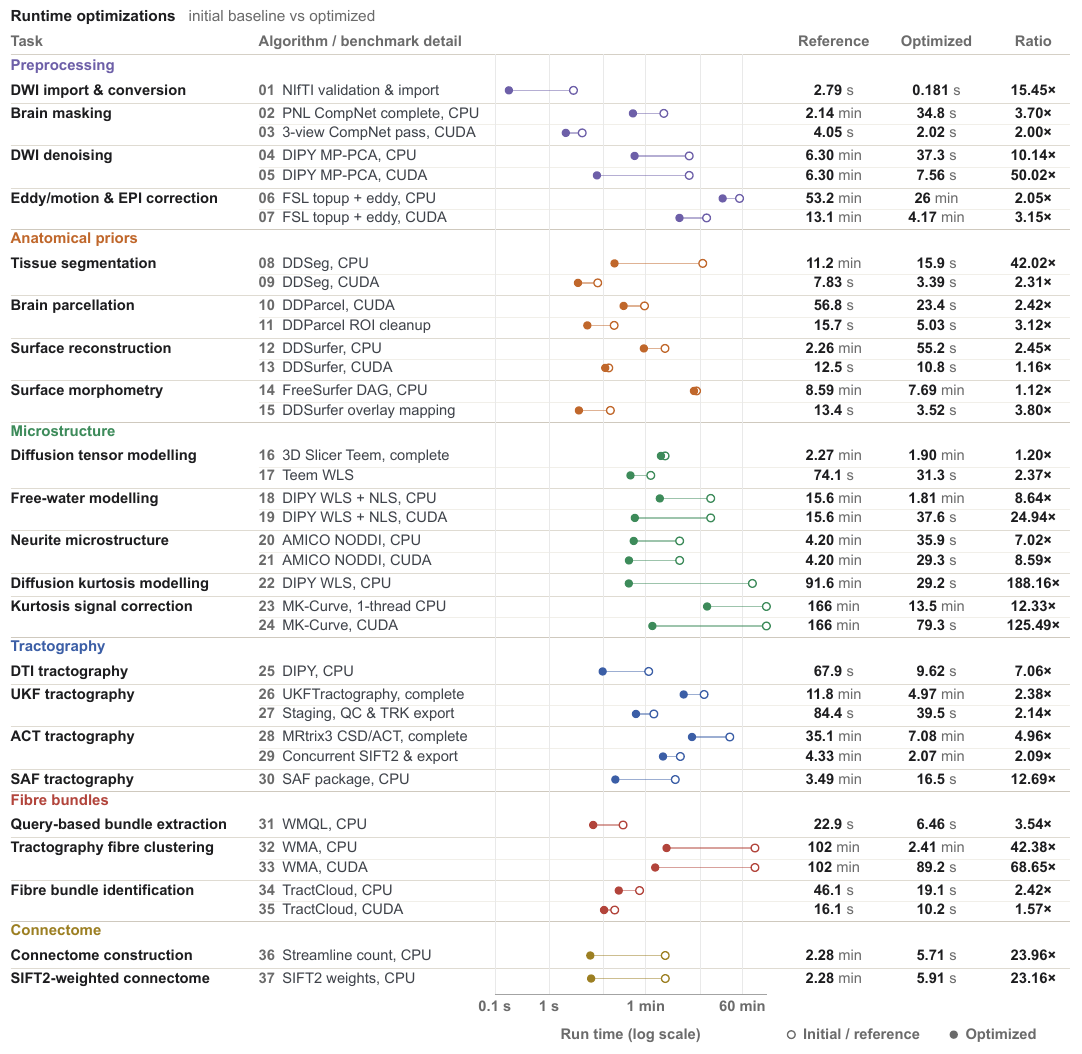}
  \caption{\textbf{Measured implementation optimisations.} Open and filled markers show initial reference and optimised runtimes across all 22 tasks in the six workflow groups, grouped by task and numbered algorithm or benchmark detail. Complete-stage rows include I/O and quality control on recorded HCP dMRI inputs (clinical 4D dMRI, $104\times104\times60\times31$, for NIfTI import, MP-PCA and FSL \texttt{topup}/\texttt{eddy}; $10^5$, $5\times10^4$ and $10^6$ streamlines for SAF, TractCloud and CSD/ACT or connectome construction), whereas sub-stage rows measure isolated local kernels. Timings are paired observations for the specified input and device, with repetitions and numerical parity recorded per benchmark; overlapping scopes are not additive.}
  \label{fig:runtime_opt}
\end{figure}

Across all paired evaluations in Fig.~\ref{fig:runtime_opt}, reference and optimised implementations (Section~\ref{sec:opt_methods}) use matched inputs and hyperparameters; agreement is reported as exact output identity or method-specific numerical parity, as recorded for each comparison. Evaluation scope and replication vary by task: the clinical NIfTI import comparison uses the median of three repetitions ($104\times104\times60\times31$), whereas other entries include individual paired executions, and are not presented as multi-subject averages. Overlapping complete-module and sub-stage scopes are not additive and must not be interpreted as end-to-end workflow speedups. For optional CUDA multi-tensor UKF filtering (\texttt{ukf-gpu}), HCP whole-brain tracking ($b\approx3{,}000\text{ s mm}^{-2}$, 1.25~mm isotropic, 108 volumes, Simple2T, 3 seeds per voxel, ${\sim}5.8\times10^5$ streamlines) is reduced from 2,015.6~s on a 16-core Intel Xeon Gold 6330 CPU to 332.0~s in FP64 ($6.07\times$) and 329.5~s in guarded mixed precision ($6.12\times$) on an NVIDIA RTX 4090 GPU with 0~mm maximum stored position error (whereas Fig.~\ref{fig:runtime_opt} reports the paired baseline-versus-optimised CPU UKF stage including staging, threading and QC/TRK I/O, $710.6~\text{s}\to 298.3~\text{s}$, $2.38\times$, and Fig.~\ref{fig:runtime} reports the corresponding optimised CPU stage across reference hosts).

\subsection{Multi-Subject Cohort Scheduling Evaluation}
\label{sec:cohort_results}

\begin{figure}[!htbp]
  \centering
  \panelbox{\includegraphics[width=\dimexpr\textwidth-0.8pt\relax]{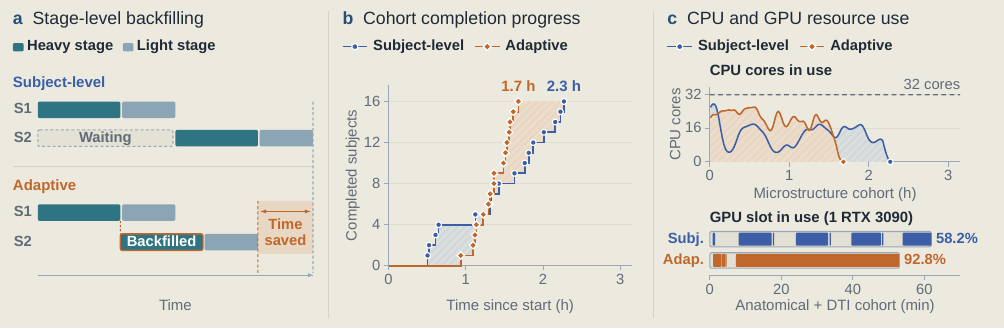}}
  \caption{\textbf{Multi-subject batch processing with resource-aware scheduling.} \textbf{a}, Stage-level backfilling compared with fixed subject-level concurrency. \textbf{b}, Cohort completion progress on the 16-subject HCP-YA microstructure cohort (32 CPU cores). \textbf{c}, Instantaneous CPU core usage on the microstructure cohort (top) and single-GPU stage-slot occupancy on one NVIDIA RTX 3090 GPU in the median-speedup anatomical priors + DTI run (bottom; 58.2\% vs 92.8\%).}
  \label{fig:cohort_sched}
\end{figure}

Across 16-subject HCP cohorts on isolated 32-CPU arms, adaptive stage admission (Section~\ref{sec:cohort_methods}) reduces total cohort wall time by 10.4--26.0\% across all five analytical modules compared with fixed subject-level concurrency (10.4\% for anatomical priors, 26.0\% for microstructure, 18.3\% for tractography, 12.3\% for fibre bundles and 12.3\% for connectome; Fig.~\ref{fig:cohort_sched}b--c). Under coordinated single-GPU and CPU execution on the 16-subject HCP-YA \emph{Anatomical priors + DTI} workflow across three paired repeats ($n=3$; dual Intel Xeon Gold 6330 workstation constrained per arm to one dedicated NVIDIA GeForce RTX 3090 GPU, 32 CPU threads and a 224~GiB RAM budget), adaptive stage scheduling reduces median batch makespan by 14.4\% (from 61.92 to 52.99~min; median paired speedup $1.168\times$), raises cohort throughput from 15.50 to 18.12~subjects/h, and increases GPU stage-slot occupancy from 58.8\% to 92.3\% (58.2\% vs 92.8\% in the representative run plotted in Fig.~\ref{fig:cohort_sched}c). All 16/16 participants pass automated QC in every run, with numerically identical native DTI scalar maps and GPU-based DDSeg tissue segmentations across policies ($\max|\Delta|=0$; $\mathrm{Dice}=1.000$) and downstream DDParcel and DDSurfer outputs matching fixed-thread same-policy test--retest repeatability.

\newpage
\section{Discussion}

\subsection{Applications}

Leveraging the derived anatomical priors, SlicerDSpace supports new computational dMRI analyses, offering insights into brain organisation and disease-related changes. For example, Cho et al.~\cite{Cho2024iFW} use DDSeg to estimate the cerebrospinal fluid (CSF) contribution to $T_2$-corrected cortical free-water measurements \cite{Pasternak2009FreeWater}, identifying elevated cortical interstitial free water preceding accelerated cortical volume changes in individuals at clinical high risk for psychosis. He et al.~\cite{He2025DeepNuParc} use DDParcel to delineate the amygdala and thalamus---along with their connected cortical regions---directly from dMRI, achieving accurate reconstruction of connectivity profiles to investigate their fine-scale organisation through connectivity-based subdivisions. Li et al.~\cite{Li2026DDSurfer} demonstrate the use of DDSurfer in superficial white-matter tracking to achieve improved anatomical plausibility using dMRI-derived surface reconstruction. Further, cortical microstructural studies also reveal reduced neurite density in mild cognitive impairment despite preserved cortical thickness \cite{Vogt2020CorticalAD}, associations between cortical neurite density and amyloid--tau pathology \cite{Vogt2022AmyloidTau}, and microstructural abnormalities in multiple sclerosis \cite{Preziosa2022CorticalMS}. These studies provide a basis for the potential of combining DDSurfer-derived cortical morphology \cite{Li2026DDSurfer} with diffusion-based microstructural measures to investigate disease-related cortical changes.

By providing segmentation of ROIs directly from dMRI and supporting widely used diffusion modelling methods, SlicerDSpace enables regional microstructural quantification for studying tissue alterations across different populations (e.g., health vs disease). In the literature, many studies demonstrate the value of dMRI-based microstructural analysis for studying brain diseases. For example, Pasternak et al.~\cite{Pasternak2012FreeWaterSchiz} use free-water imaging to distinguish widespread extracellular water increases from localised reductions in free-water-corrected fractional anisotropy in the frontal lobe white matter of patients with first-episode schizophrenia. In multiple sclerosis, Margoni et al.~\cite{Margoni2022NODDIMS} find that NODDI reveals more extensive abnormalities in normal-appearing white matter than conventional DTI measures. Similarly, Wang et al.~\cite{Wang2011DKIPD} demonstrate that DKI-derived measures in the basal ganglia provide better discrimination between patients with Parkinson's disease and healthy controls than conventional diffusion tensor measures. SlicerDSpace allows users to perform such studies or to apply similar analytical strategies while achieving more accurate ROI delineation by avoiding inter-modality registration errors.

With its tractography and fibre-bundle analysis capabilities, SlicerDSpace enables study of the structure and function of white-matter fibre pathways and structural connectomics in diverse populations. For example, our studies combining UKF tractography with WMA fibre clustering \cite{ODonnell2007WMA,ODonnell2012WMAReg} identify white-matter abnormalities in autism spectrum disorder \cite{Zhang2018Autism}, early psychosis \cite{Levitt2023Psychosis,Levitt2026Affective}, schizophrenia \cite{Joo2025Schizophrenia} and Alzheimer's disease \cite{Wang2025SWMAD}. We also apply these techniques to healthy brain research, including studies of language performance \cite{Chen2024TractGeoNet,Zekelman2022Language}, sex-specific effects \cite{Zhang2026SexDifferences}, and adolescent brain development \cite{YildizOzhan2026Pediatric}. In combination with the ORG atlas and free-water-corrected UKF modelling, we further demonstrate a successful application in neurosurgical planning research for reconstructing white-matter pathways affected by peritumoural oedema and identifying important anatomical fibre bundles in neurosurgical patients \cite{Chen2016UKFCST,Gong2018FreeWaterEdema,Noh2020SurgicalValidation}. Similarly, studies use the SAF and ACT methods integrated in SlicerDSpace to identify superficial U-fibre abnormalities in schizophrenia \cite{Kai2023SAF} and Alzheimer's disease \cite{Nie2024SurfaceSWM}, and to facilitate optic radiation reconstruction in multiple sclerosis \cite{Horbruegger2019ACTMS}. At the brain network level, SlicerDSpace supports investigations of disease-related structural connectivity changes by combining tractography with DDParcel-derived anatomical regions to construct weighted connectivity matrices \cite{Smith2015SIFT2,Yeh2019ConnectomeAssignment}. Connectome studies reveal reduced network efficiency in Alzheimer's disease \cite{Lo2010ConnectomeAD,Prescott2014ConnectomeAD}, disrupted hub connectivity in early schizophrenia \cite{Hua2023RichClub}, network alterations associated with clinical disability in multiple sclerosis \cite{Charalambous2019ConnectomeMS}, and structural connectivity disruptions related to cognitive outcomes and survival in glioma \cite{Wei2023Glioblastoma,Smolders2025Glioma}, demonstrating the potential of SlicerDSpace to support such network-level studies.

\subsection{Limitations}

\noindent\textbf{Effect of dMRI acquisition quality.} Because SlicerDSpace derives anatomical priors in native diffusion space, the fidelity of tissue segmentations, parcellations, and cortical surfaces depends on the spatial resolution, signal-to-noise ratio (SNR), and artefact level of the input dMRI data. Severe head motion, slice dropout, or uncorrected susceptibility distortions degrade tensor estimation and thus can propagate errors into anatomical reconstruction and downstream tracking or regional quantification.

\noindent\textbf{Generalisation to pathology.} DDSeg, DDParcel and DDSurfer are trained on dMRI datasets from healthy brains \cite{Zhang2021DDSeg,Zhang2024DDParcel,Li2026DDSurfer}. Applying these models to early paediatric cohorts, brains with severe neurodegenerative atrophy, or cases with prominent mass effects (such as brain tumours, stroke cavities, or surgical resections) may produce out-of-distribution errors in tissue boundaries, regional labels, or cortical surfaces, warranting careful visual inspection.

\noindent\textbf{Computational demands and runtime.} SlicerDSpace runs natively on Linux, Windows, and Apple macOS. Although it automatically allocates GPU resources when available to accelerate certain tasks, others (e.g., ACT tractography and surface morphometry) can be time-consuming due to the lack of GPU-accelerated implementations. Computation can be further slowed on CPU-only systems without a compatible NVIDIA CUDA GPU (see Section~\ref{sec:runtime} for details).

\section{Conclusion}

We have presented SlicerDSpace, an integrated 3D Slicer framework for brain microstructure, tractography, fibre-bundle and structural connectivity analyses using T1w-free anatomical priors reconstructed directly in native diffusion space. By combining DDSeg, DDParcel and DDSurfer with 22 optimised analytical tasks across preprocessing, anatomical priors, microstructure, tractography, fibre bundles and connectomes---together with automated quality control, provenance tracking, dual GUI/CLI execution and resource-aware cohort scheduling---SlicerDSpace provides a unified, reproducible platform that eliminates the requirement for paired T1w scans and inter-modality registration across desktop and server environments.

\section*{Data Availability}

Representative imaging sources include the WU-Minn HCP Young Adult study (\url{https://www.humanconnectome.org/study/hcp-young-adult}), subject to its data-use terms, and the EDDEN dataset (OpenNeuro ds004666, version 1.0.8, CC0 licence; \url{https://doi.org/10.18112/openneuro.ds004666.v1.0.8}) \cite{ManzanoPatron2024Denoising,ManzanoPatron2026EDDEN}.

\section*{Code Availability}

Source code is publicly available at \url{https://github.com/NeuroDMRI/SlicerDSpace}, and pretrained model weights, templates, platform base packages and optional white-matter atlases are distributed publicly through the repository's GitHub Releases (\url{https://github.com/NeuroDMRI/SlicerDSpace/releases}). Record the code commit and model-asset checksums with the analysis records. Project code uses a BSD 3-Clause licence; models, templates and atlases retain their individual terms.

\section*{Acknowledgements}

This work was in part supported by the National Natural Science Foundation of China (No.~62371107), the National Key R\&D Program of China (No.~2023YFE0118600), and the Science and Technology Department of Sichuan Province (No.~2026YFHZ0045). We gratefully acknowledge the developers and communities behind the open-source neuroimaging platforms, algorithms and atlases integrated or adapted in SlicerDSpace, including 3D Slicer (and Teem), SlicerDMRI, UKF\allowbreak Tractography, DIPY, AMICO, MK-Curve, MRtrix3, FSL, FreeSurfer, \texttt{dcm2niix}, CNN-\hspace{0pt}Diffusion-\hspace{0pt}MRIBrain-\hspace{0pt}Segmentation, surface-based short association fibre (SAF) tracking, WMQL, White\allowbreak Matter\allowbreak Analysis (WMA), TractCloud, and the ORG, East--West and NABA white-matter atlases. We also thank the WU-Minn Human Connectome Project (HCP) and EDDEN (OpenNeuro ds004666) consortia for providing open-access dMRI datasets used to demonstrate and validate this framework.

\begingroup
\linespread{1.02}\selectfont
\footnotesize
\setlength{\bibsep}{2.5pt}
\bibliographystyle{unsrt}
\bibliography{references}
\endgroup

\end{document}

%% file: tables/table1_comparison.tex
\begin{table}[!htbp]
\centering
\caption{Comparison of diffusion MRI and neuroimaging pipelines.}
\label{tab:1}
\scriptsize
\setlength{\tabcolsep}{3.0pt}
\renewcommand{\arraystretch}{1.20}
\begin{tabular}{@{}
  >{\raggedright\arraybackslash}p{0.135\textwidth}
  >{\raggedright\arraybackslash}p{0.135\textwidth}
  >{\raggedright\arraybackslash}p{0.13\textwidth}
  >{\raggedright\arraybackslash}p{0.13\textwidth}
  >{\raggedright\arraybackslash}p{0.13\textwidth}
  >{\raggedright\arraybackslash}p{0.125\textwidth}
  >{\raggedright\arraybackslash}p{0.115\textwidth}
@{}}
\toprule
\textbf{Tool} & \textbf{Anatomical priors} & \textbf{Microstructure} & \textbf{Tractography} & \textbf{Bundle analysis} & \textbf{Connectivity} & \textbf{Interface} \\
\midrule
TRACULA \cite{Yendiki2011TRACULA} & T1w-derived & DTI & MCMC & Atlas-guided pathways & --- & CLI; Freeview \\
QSIPrep \cite{Cieslak2021QSIPrep} & T1w-derived & --- & --- & --- & --- & CLI \\
QSIRecon \cite{Cieslak2026HBCD} & T1w-derived & DTI, DKI, NODDI & iFOD2, ACT & AutoTrack, pyAFQ & Streamline counts, SIFT2 weights & CLI \\
TractoFlow \cite{Theaud2020TractoFlow} & T1w-derived & DTI & PFT & --- & --- & CLI; Nextflow \\
DSI Studio \cite{Yeh2025DSIStudio} & --- & DTI & DET & AutoTrack & Streamline counts & GUI; CLI \\
MRtrix3 \cite{Tournier2019MRtrix3} & T1w-derived / User-supplied & DTI, DKI & iFOD2, ACT & --- & Streamline counts, SIFT2 weights & CLI; mrview \\
DIPY \cite{Garyfallidis2014DIPY} & User-supplied & DTI, DKI, FW & EuDX, PFT, PTT & RecoBundles & Streamline counts & Python; CLI \\
FDT / FSL \cite{Jenkinson2012FSL} & --- & DTI & PROBTRACKX2 & --- & Streamline counts & GUI; CLI \\
ExploreDTI \cite{Leemans2009ExploreDTI} & --- & DTI, DKI & DET, WB & --- & Streamline counts & GUI; MATLAB \\
NODDI toolbox \cite{Zhang2012NODDI} & --- & NODDI & --- & --- & --- & MATLAB \\
SlicerDMRI \cite{Zhang2020SlicerDMRI,Norton2017SlicerDMRI} & --- & DTI & DET, UKF & WMQL, WMA, TractCloud & --- & 3D Slicer GUI; Python; CLI \\
\midrule
\textbf{SlicerDSpace \mbox{(this work)}} & \textbf{dMRI-derived} & \textbf{DTI, DKI, FW, NODDI, MK-Curve} & \textbf{DTI, UKF, SAF, iFOD2, ACT} & \textbf{WMQL, WMA, TractCloud} & \textbf{Streamline counts, SIFT2 weights} & \textbf{3D Slicer GUI; Python; CLI} \\
\bottomrule
\end{tabular}\par\vspace{5pt}
\begin{minipage}{\textwidth}
\scriptsize\raggedright\urlstyle{same}
\textit{Abbreviations}: ACT, anatomically constrained tractography; CLI, command-line interface; DET, deterministic tracking; DKI, diffusion kurtosis imaging; DTI, diffusion tensor imaging; EuDX, Euler Delta Crossings; FW, free water; GUI, graphical user interface; iFOD2, second-order integration over fibre orientation distributions; MCMC, Markov chain Monte Carlo; NODDI, neurite orientation dispersion and density imaging; PFT, particle filtering tractography; PTT, parallel transport tractography; pyAFQ, Python Automated Fiber Quantification; SAF, short association fibres; SIFT2, spherical-deconvolution informed filtering of tractograms 2; UKF, unscented Kalman filter; WB, wild-bootstrap tractography; WMA, WhiteMatterAnalysis; WMQL, white matter query language; ---, not included in the standard workflow.\\[2pt]
\textit{Software websites:}
TRACULA: \url{https://surfer.nmr.mgh.harvard.edu/fswiki/Tracula};
QSIPrep: \url{https://qsiprep.readthedocs.io/};
QSIRecon: \url{https://qsirecon.readthedocs.io/};
TractoFlow: \url{https://tractoflow-documentation.readthedocs.io/};
DSI Studio: \url{https://dsi-studio.labsolver.org/};
MRtrix3: \url{https://www.mrtrix.org/};
DIPY: \url{https://dipy.org/};
FSL: \url{https://fsl.fmrib.ox.ac.uk/fsl/docs/};
ExploreDTI: \url{https://www.exploredti.com/};
NODDI Toolbox: \url{https://www.nitrc.org/projects/noddi_toolbox/};
SlicerDMRI: \url{https://dmri.slicer.org/};
SlicerDSpace: \url{https://github.com/NeuroDMRI/SlicerDSpace}.
\end{minipage}
\end{table}

%% file: tables/table2_modules.tex
\begin{table}[!htbp]
\centering
\caption{Analysis tasks, key toolkits and functional descriptions.}
\label{tab:2}
\scriptsize
\setlength{\tabcolsep}{3.5pt}
\renewcommand{\arraystretch}{1.15}
\begin{tabular}{@{}
  >{\raggedright\arraybackslash}p{0.12\textwidth}
  >{\raggedright\arraybackslash}p{0.195\textwidth}
  >{\raggedright\arraybackslash}p{0.195\textwidth}
  >{\raggedright\arraybackslash}p{0.43\textwidth}
@{}}
\toprule
\textbf{Stage} & \textbf{Task} & \textbf{Key toolkits} & \textbf{Description} \\
\midrule
\multirow{4}{0.12\textwidth}{\textbf{Preprocessing}}
 & DWI import and conversion & dcm2niix; DWIConvert & Convert DICOM, NIfTI and NRRD inputs into a standardised NIfTI format with corresponding $b$-values and $b$-vectors \\
 & Brain masking & CNN-\hspace{0pt}Diffusion-\hspace{0pt}MRIBrain-\hspace{0pt}Segmentation & Isolate intracranial brain tissue from background to generate a native-space binary mask \\
 & DWI denoising & DIPY (MP-PCA) & Suppress random thermal noise across diffusion volumes while preserving anatomical details \\
 & Eddy-current/motion and EPI distortion correction & FSL (eddy, topup) & Compensate for susceptibility distortions, eddy currents and head motion with $b$-rotation \\
\midrule
\multirow{4}{0.12\textwidth}{\textbf{Anatomical priors}}
 & Tissue segmentation & DDSeg & Segment the brain tissues into WM, GM, and CSF in native diffusion space \\
 & Brain parcellation & DDParcel & Parcellate the whole brain into 101 cortical and subcortical regions in native diffusion space \\
 & Cortical surface reconstruction & DDSurfer & Reconstruct bilateral white-matter and pial surfaces in native space \\
 & Surface morphometry & FreeSurfer & Quantify vertex-wise cortical morphology (such as thickness, curvature, and area) and atlas labels \\
\midrule
\multirow{5}{0.12\textwidth}{\textbf{Microstructure}}
 & Diffusion tensor modelling & 3D Slicer (Teem) & Compute diffusion tensors and their derived microstructural parameters, such as FA, MD, AD, and RD \\
 & Free-water modelling & DIPY & Separate extracellular isotropic free-water contamination from tissue-specific diffusivity \\
 & Neurite microstructure & AMICO (NODDI) & Quantify intracellular neurite density (NDI), orientation dispersion (ODI) and CSF fraction \\
 & Diffusion kurtosis modelling & DIPY & Quantify non-Gaussian water diffusion restriction and complexity via MK, AK and RK maps \\
 & Kurtosis signal correction & MK-Curve & Identify and correct physiologically implausible kurtosis voxels caused by signal noise \\
\midrule
\multirow{4}{0.12\textwidth}{\textbf{Tractography}}
 & DTI tractography & DIPY & Perform classic single-tensor-based white matter fibre tracking along principal diffusion orientations \\
 & UKF tractography & UKFTractography & Perform multi-fibre tractography that jointly estimates tensors and tracks streamlines for improved tracking in crossing fibre regions \\
 & ACT tractography & MRtrix3 (CSD, iFOD2, ACT); DDSeg & Perform anatomically constrained fibre tracking that uses tissue-type information to restrict streamlines to biologically plausible pathways \\
 & SAF tractography & SAF package; DDSurfer & Reconstruct short-range superficial fibres connecting adjacent gyri guided by cortical surfaces \\
\midrule
\multirow{3}{0.12\textwidth}{\textbf{Fibre bundles}}
 & Query-based bundle extraction & WMQL; DDParcel & Extract anatomically named white-matter pathways from tractograms by anatomical region traversal rules \\
 & Tractography fibre clustering & WhiteMatterAnalysis & Group whole-brain streamlines into consistent anatomical fibre clusters \\
 & Fibre bundle identification & TractCloud & Identify anatomical fibre bundles without registration while leveraging deep learning for efficient processing \\
\midrule
\multirow{2}{0.12\textwidth}{\textbf{Connectome}}
 & Connectome construction & MRtrix3 (tck2connectome); Python; DDParcel & Map inter-regional structural connectivity into count-weighted (MRtrix3/Python) or length/scalar-weighted (Python) network matrices \\
 & SIFT2-weighted connectome & MRtrix3 (tcksift2, tck2connectome); DDParcel & Calibrate streamline weights (tcksift2) and aggregate them into quantitative connectomes (tck2connectome) \\
\bottomrule
\end{tabular}\par\vspace{5pt}
\begin{minipage}{\textwidth}
\scriptsize\raggedright
\textit{Abbreviations}: ACT, anatomically constrained tractography; AD, axial diffusivity; AK, axial kurtosis; AMICO, Accelerated Microstructure Imaging via Convex Optimization; CNN, convolutional neural network; CSD, constrained spherical deconvolution; CSF, cerebrospinal fluid; DICOM, Digital Imaging and Communications in Medicine; DIPY, Diffusion Imaging in Python; DTI, diffusion tensor imaging; DWI, diffusion-weighted imaging; EPI, echo-planar imaging; FA, fractional anisotropy; FSL, FMRIB Software Library; GM, grey matter; iFOD2, second-order integration over fibre orientation distributions; MD, mean diffusivity; MK, mean kurtosis; MP-PCA, Marchenko--Pastur principal component analysis; NDI, neurite density index; NIfTI, Neuroimaging Informatics Technology Initiative; NODDI, neurite orientation dispersion and density imaging; NRRD, nearly raw raster data; ODI, orientation dispersion index; RD, radial diffusivity; RK, radial kurtosis; SAF, short association fibres; SIFT2, spherical-deconvolution informed filtering of tractograms 2; UKF, unscented Kalman filter; WM, white matter; WMQL, white matter query language.
\end{minipage}
\end{table}

%% file: SlicerDSpace_arXiv.bbl
\begin{thebibliography}{10}

\bibitem{Basser1994DTI}
P.J. Basser, J.~Mattiello, and D.~LeBihan.
\newblock {MR diffusion tensor spectroscopy and imaging}.
\newblock {\em Biophys. J.}, 66:259--267, 1994.

\bibitem{Basser2000Tractography}
P.~J. Basser, S.~Pajevic, C.~Pierpaoli, J.~Duda, and A.~Aldroubi.
\newblock {\textit{In vivo} fiber tractography using DT-MRI data}.
\newblock {\em Magn. Reson. Med.}, 44(4):625--632, 2000.

\bibitem{Novikov2019Microstructure}
Dmitry~S. Novikov, Els Fieremans, Sune~N. Jespersen, and Valerij~G. Kiselev.
\newblock Quantifying brain microstructure with diffusion {MRI}: Theory and
  parameter estimation.
\newblock {\em NMR Biomed.}, 32(4):e3998, 2019.

\bibitem{Jeurissen2019Tractography}
Ben Jeurissen, Maxime Descoteaux, Susumu Mori, and Alexander Leemans.
\newblock Diffusion {MRI} fiber tractography of the brain.
\newblock {\em NMR Biomed.}, 32(4):e3785, 2019.

\bibitem{Sotiropoulos2019Connectomes}
Stamatios~N. Sotiropoulos and Andrew Zalesky.
\newblock Building connectomes using diffusion {MRI}: why, how and but.
\newblock {\em NMR Biomed.}, 32(4):e3752, 2019.

\bibitem{Lebel2011Development}
C.~Lebel and C.~Beaulieu.
\newblock {Longitudinal Development of Human Brain Wiring Continues from
  Childhood into Adulthood}.
\newblock {\em J. Neurosci.}, 31:10937--10947, 2011.

\bibitem{Yeatman2014Lifespan}
Jason~D. Yeatman, Brian~A. Wandell, and Aviv~A. Mezer.
\newblock {Lifespan maturation and degeneration of human brain white matter}.
\newblock {\em Nat. Commun.}, 5:4932, 2014.

\bibitem{Ciccarelli2008Disorders}
Olga Ciccarelli, Marco Catani, Heidi Johansen-Berg, Chris Clark, and Alan
  Thompson.
\newblock {Diffusion-based tractography in neurological disorders: concepts,
  applications, and future developments}.
\newblock {\em Lancet Neurol.}, 7:715--727, 2008.

\bibitem{Essayed2017Neurosurgery}
Walid~I. Essayed, Fan Zhang, Prashin Unadkat, G.~Rees Cosgrove, Alexandra~J.
  Golby, and Lauren~J. O'Donnell.
\newblock {White matter tractography for neurosurgical planning: A
  topography-based review of the current state of the art}.
\newblock {\em Neuroimage Clin.}, 15:659--672, 2017.

\bibitem{Zhang2021DDSeg}
Fan Zhang, Anna Breger, Kang Ik~Kevin Cho, Lipeng Ning, Carl-Fredrik Westin,
  Lauren~J. O'Donnell, and Ofer Pasternak.
\newblock {Deep learning based segmentation of brain tissue from diffusion
  MRI}.
\newblock {\em Neuroimage}, 233:117934, 2021.

\bibitem{Zhang2024DDParcel}
Fan Zhang, Kang Ik~Kevin Cho, Johanna Seitz-Holland, Lipeng Ning, Jon~Haitz
  Legarreta, Yogesh Rathi, Carl-Fredrik Westin, Lauren~J. O'Donnell, and Ofer
  Pasternak.
\newblock {DDParcel: Deep Learning Anatomical Brain Parcellation From Diffusion
  MRI}.
\newblock {\em IEEE Trans. Med. Imaging}, 43:1191--1202, 2024.

\bibitem{Smith2012ACT}
Robert~E. Smith, Jacques-Donald Tournier, Fernando Calamante, and Alan
  Connelly.
\newblock {Anatomically-constrained tractography: Improved diffusion MRI
  streamlines tractography through effective use of anatomical information}.
\newblock {\em Neuroimage}, 62:1924--1938, 2012.

\bibitem{Shastin2022SAF}
Dmitri Shastin, Sila Genc, Greg~D. Parker, Kristin Koller, Chantal~M.W. Tax,
  John Evans, Khalid Hamandi, William~P. Gray, Derek~K. Jones, and Maxime
  Chamberland.
\newblock {Surface-based tracking for short association fibre tractography}.
\newblock {\em Neuroimage}, 260:119423, 2022.

\bibitem{Yeh2019ConnectomeAssignment}
Chun-Hung Yeh, Robert~E. Smith, Thijs Dhollander, Fernando Calamante, and Alan
  Connelly.
\newblock {Connectomes from streamlines tractography: Assigning streamlines to
  brain parcellations is not trivial but highly consequential}.
\newblock {\em Neuroimage}, 199:160--171, 2019.

\bibitem{Andersson2003Topup}
Jesper~L.R. Andersson, Stefan Skare, and John Ashburner.
\newblock {How to correct susceptibility distortions in spin-echo echo-planar
  images: application to diffusion tensor imaging}.
\newblock {\em Neuroimage}, 20:870--888, 2003.

\bibitem{Fedorov2012Slicer}
Andriy Fedorov, Reinhard Beichel, Jayashree Kalpathy-Cramer, Julien Finet,
  Jean-Christophe Fillion-Robin, Sonia Pujol, Christian Bauer, Dominique
  Jennings, Fiona Fennessy, Milan Sonka, John Buatti, Stephen Aylward, James~V.
  Miller, Steve Pieper, and Ron Kikinis.
\newblock {3D Slicer as an image computing platform for the Quantitative
  Imaging Network}.
\newblock {\em Magn. Reson. Imaging}, 30:1323--1341, 2012.

\bibitem{Li2026DDSurfer}
Chengjin Li, Wei Zhang, Xi~Zhu, Yuqian Chen, Nir~A. Sochen, Jarrett Rushmore,
  Carl-Fredrik Westin, Yogesh Rathi, Lauren~J. O'Donnell, Ofer Pasternak, and
  Fan Zhang.
\newblock {DDSurfer: A Weakly-Supervised Dual-Stream Deep Learning Framework
  for Cortical Surface Reconstruction From Diffusion MRI}.
\newblock {\em Adv. Sci.}, 13:e76596, 2026.

\bibitem{Zhang2020SlicerDMRI}
Fan Zhang, Thomas Noh, Parikshit Juvekar, Sarah~F. Frisken, Laura Rigolo,
  Isaiah Norton, Tina Kapur, Sonia Pujol, William Wells, Alex Yarmarkovich,
  Gordon Kindlmann, Demian Wassermann, Raul San Jose~Estepar, Yogesh Rathi, Ron
  Kikinis, Hans~J. Johnson, Carl-Fredrik Westin, Steve Pieper, Alexandra~J.
  Golby, and Lauren~J. O'Donnell.
\newblock {SlicerDMRI: Diffusion MRI and Tractography Research Software for
  Brain Cancer Surgery Planning and Visualization}.
\newblock {\em JCO Clin. Cancer Inform.}, 4:299--309, 2020.

\bibitem{Malcolm2009UKF}
James~G. Malcolm, Martha~E. Shenton, and Yogesh Rathi.
\newblock {Two-Tensor Tractography Using a Constrained Filter}.
\newblock In G.-Z. Yang, D.~Hawkes, D.~Rueckert, A.~Noble, and C.~Taylor,
  editors, {\em Medical Image Computing and Computer-Assisted Intervention --
  MICCAI 2009}, volume 5761 of {\em Lecture Notes in Computer Science}, pages
  894--902. Springer, Berlin, Heidelberg, 2009.

\bibitem{Malcolm2010UKF}
James~G. Malcolm, Martha~E. Shenton, and Yogesh Rathi.
\newblock {Filtered Multitensor Tractography}.
\newblock {\em IEEE Trans. Med. Imaging}, 29:1664--1675, 2010.

\bibitem{Chen2016UKFCST}
Zhenrui Chen, Yanmei Tie, Olutayo Olubiyi, Fan Zhang, Alireza Mehrtash, Laura
  Rigolo, Pegah Kahali, Isaiah Norton, Ofer Pasternak, Yogesh Rathi,
  Alexandra~J. Golby, and Lauren~J. O'Donnell.
\newblock Corticospinal tract modeling for neurosurgical planning by tracking
  through regions of peritumoral edema and crossing fibers using two-tensor
  unscented kalman filter tractography.
\newblock {\em Int. J. Comput. Assist. Radiol. Surg.}, 11(8):1475--1486, 2016.

\bibitem{Gong2018FreeWaterEdema}
Shun Gong, Fan Zhang, Isaiah Norton, Walid~I. Essayed, Prashin Unadkat, Laura
  Rigolo, Ofer Pasternak, Yogesh Rathi, Lijun Hou, Alexandra~J. Golby, and
  Lauren~J. O'Donnell.
\newblock Free water modeling of peritumoral edema using multi-fiber
  tractography: Application to tracking the arcuate fasciculus for
  neurosurgical planning.
\newblock {\em PLoS ONE}, 13(5):e0197056, 2018.

\bibitem{Zhang2024SWM}
Fan Zhang, Yuqian Chen, Lipeng Ning, Jarrett Rushmore, Qiang Liu, Mubai Du,
  Shiva Hassanzadeh-Behbahani, Jon~Haitz Legarreta, Edward Yeterian, Nikos
  Makris, Yogesh Rathi, and Lauren~J. O'Donnell.
\newblock {Assessment of the Depiction of Superficial White Matter Using
  Ultra-High-Resolution Diffusion MRI}.
\newblock {\em Hum. Brain Mapp.}, 45(14):e70041, 2024.

\bibitem{Zhang2019MKCurve}
Fan Zhang, Lipeng Ning, Lauren~J. O'Donnell, and Ofer Pasternak.
\newblock {MK-curve - Characterizing the relation between mean kurtosis and
  alterations in the diffusion MRI signal}.
\newblock {\em Neuroimage}, 196:68--80, 2019.

\bibitem{Jensen2005DKI}
Jens~H. Jensen, Joseph~A. Helpern, Anita Ramani, Hanzhang Lu, and Kyle
  Kaczynski.
\newblock {Diffusional kurtosis imaging: The quantification of non-gaussian
  water diffusion by means of magnetic resonance imaging}.
\newblock {\em Magn. Reson. Med.}, 53:1432--1440, 2005.

\bibitem{Cho2024iFW}
Kang Ik~K. Cho, Fan Zhang, Nora Penzel, Johanna Seitz-Holland, Yingying Tang,
  Tianhong Zhang, Lihua Xu, Huijun Li, Matcheri Keshavan, Susan
  Whitfield-Gabrieli, Margaret Niznikiewicz, William~S. Stone, Jijun Wang,
  Martha~E. Shenton, and Ofer Pasternak.
\newblock {Excessive interstitial free-water in cortical gray matter preceding
  accelerated volume changes in individuals at clinical high risk for
  psychosis}.
\newblock {\em Mol. Psychiatry}, 29:3623--3634, 2024.

\bibitem{Pasternak2009FreeWater}
Ofer Pasternak, Nir Sochen, Yaniv Gur, Nathan Intrator, and Yaniv Assaf.
\newblock {Free water elimination and mapping from diffusion MRI}.
\newblock {\em Magn. Reson. Med.}, 62:717--730, 2009.

\bibitem{ODonnell2007WMA}
Lauren~J. O'Donnell and Carl-Fredrik Westin.
\newblock {Automatic Tractography Segmentation Using a High-Dimensional White
  Matter Atlas}.
\newblock {\em IEEE Trans. Med. Imaging}, 26(11):1562--1575, 2007.

\bibitem{ODonnell2012WMAReg}
Lauren~J. O'Donnell, William~M. Wells, III, Alexandra~J. Golby, and
  Carl-Fredrik Westin.
\newblock {Unbiased Groupwise Registration of White Matter Tractography}.
\newblock In N.~Ayache, H.~Delingette, P.~Golland, and K.~Mori, editors, {\em
  Medical Image Computing and Computer-Assisted Intervention -- MICCAI 2012},
  volume 7512 of {\em Lecture Notes in Computer Science}, pages 123--130.
  Springer, Berlin, Heidelberg, 2012.

\bibitem{Xue2023TractCloud}
Tengfei Xue, Yuqian Chen, Chaoyi Zhang, Alexandra~J. Golby, Nikos Makris,
  Yogesh Rathi, Weidong Cai, Fan Zhang, and Lauren~J. O'Donnell.
\newblock {TractCloud: Registration-Free Tractography Parcellation with a Novel
  Local-Global Streamline Point Cloud Representation}.
\newblock In Hayit Greenspan, Anant Madabhushi, Parvin Mousavi, Septimiu
  Salcudean, James Duncan, Tanveer Syeda-Mahmood, and Russell Taylor, editors,
  {\em Medical Image Computing and Computer Assisted Intervention -- MICCAI
  2023}, volume 14227 of {\em Lecture Notes in Computer Science}, pages
  409--419. Springer Nature Switzerland, Cham, 2023.

\bibitem{Zhang2018ORGAtlas}
Fan Zhang, Ye~Wu, Isaiah Norton, Laura Rigolo, Yogesh Rathi, Nikos Makris, and
  Lauren~J. O'Donnell.
\newblock {An anatomically curated fiber clustering white matter atlas for
  consistent white matter tract parcellation across the lifespan}.
\newblock {\em Neuroimage}, 179:429--447, 2018.

\bibitem{Li2024CrossPopAtlas}
Yijie Li, Wei Zhang, Ye~Wu, Li~Yin, Ce~Zhu, Yuqian Chen, Suheyla
  Cetin-Karayumak, Kang Ik~K. Cho, Leo~R. Zekelman, Jarrett Rushmore, Yogesh
  Rathi, Nikos Makris, Lauren~J. O'Donnell, and Fan Zhang.
\newblock {A diffusion MRI tractography atlas for concurrent white matter
  mapping across Eastern and Western populations}.
\newblock {\em Sci. Data}, 11:787, 2024.

\bibitem{Zhang2026NeonateAdultAtlas}
Wei Zhang, Yijie Li, Ruixi Zheng, Nir~A. Sochen, Yuqian Chen, Leo~R. Zekelman,
  Ofer Pasternak, Jarrett Rushmore, Yogesh Rathi, Nikos Makris, Lauren~J.
  O'Donnell, and Fan Zhang.
\newblock {Cross-population white matter atlas creation for concurrent mapping
  of brain connections in neonates and adults with diffusion MRI tractography}.
\newblock {\em Fundam. Res.}, 6(3):1838--1847, 2026.

\bibitem{Palanivelu2020PNLCNN}
Senthil Palanivelu, Suheyla Cetin~Karayumak, Tashrif Billah, Ryan Zurrin,
  Sylvain Bouix, and Yogesh Rathi.
\newblock {CNN based diffusion MRI brain segmentation tool}.
\newblock Zenodo, 2020.

\bibitem{CetinKarayumak2024ABCD}
Suheyla Cetin-Karayumak, Fan Zhang, Ryan Zurrin, Tashrif Billah, Leo Zekelman,
  Nikos Makris, Steve Pieper, Lauren~J. O'Donnell, and Yogesh Rathi.
\newblock {Harmonized diffusion MRI data and white matter measures from the
  Adolescent Brain Cognitive Development Study}.
\newblock {\em Sci. Data}, 11:249, 2024.

\bibitem{Veraart2016MPPCA}
Jelle Veraart, Dmitry~S. Novikov, Daan Christiaens, Benjamin Ades-aron, Jan
  Sijbers, and Els Fieremans.
\newblock {Denoising of diffusion MRI using random matrix theory}.
\newblock {\em Neuroimage}, 142:394--406, 2016.

\bibitem{Garyfallidis2014DIPY}
Eleftherios Garyfallidis, Matthew Brett, Bagrat Amirbekian, Ariel Rokem, Stefan
  van~der Walt, Maxime Descoteaux, Ian Nimmo-Smith, and {Dipy Contributors}.
\newblock {Dipy, a library for the analysis of diffusion MRI data}.
\newblock {\em Front. Neuroinform.}, 8:8, 2014.

\bibitem{Andersson2016Eddy}
Jesper~L.R. Andersson and Stamatios~N. Sotiropoulos.
\newblock {An integrated approach to correction for off-resonance effects and
  subject movement in diffusion MR imaging}.
\newblock {\em Neuroimage}, 125:1063--1078, 2016.

\bibitem{Jenkinson2012FSL}
Mark Jenkinson, Christian~F. Beckmann, Timothy~E.J. Behrens, Mark~W. Woolrich,
  and Stephen~M. Smith.
\newblock {FSL}.
\newblock {\em Neuroimage}, 62:782--790, 2012.

\bibitem{Tournier2019MRtrix3}
J-Donald Tournier, Robert Smith, David Raffelt, Rami Tabbara, Thijs Dhollander,
  Maximilian Pietsch, Daan Christiaens, Ben Jeurissen, Chun-Hung Yeh, and Alan
  Connelly.
\newblock {MRtrix3: A fast, flexible and open software framework for medical
  image processing and visualisation}.
\newblock {\em Neuroimage}, 202:116137, 2019.

\bibitem{Tournier2007CSD}
J-Donald Tournier, Fernando Calamante, and Alan Connelly.
\newblock {Robust determination of the fibre orientation distribution in
  diffusion MRI: Non-negativity constrained super-resolved spherical
  deconvolution}.
\newblock {\em Neuroimage}, 35:1459--1472, 2007.

\bibitem{Jeurissen2014MSMTCSD}
Ben Jeurissen, Jacques-Donald Tournier, Thijs Dhollander, Alan Connelly, and
  Jan Sijbers.
\newblock {Multi-tissue constrained spherical deconvolution for improved
  analysis of multi-shell diffusion MRI data}.
\newblock {\em Neuroimage}, 103:411--426, 2014.

\bibitem{Tournier2010iFOD2}
J.-Donald Tournier, Fernando Calamante, and Alan Connelly.
\newblock Improved probabilistic streamlines tractography by 2nd order
  integration over fibre orientation distributions.
\newblock Proceedings of the 18th Annual Meeting of the International Society
  for Magnetic Resonance in Medicine (ISMRM), 2010.
\newblock Abstract 1670.

\bibitem{Smith2015SIFT2}
Robert~E. Smith, Jacques-Donald Tournier, Fernando Calamante, and Alan
  Connelly.
\newblock {SIFT2: Enabling dense quantitative assessment of brain white matter
  connectivity using streamlines tractography}.
\newblock {\em Neuroimage}, 119:338--351, 2015.

\bibitem{Daducci2015AMICO}
Alessandro Daducci, Erick~J. Canales-Rodr{\'{i}}guez, Hui Zhang, Tim~B. Dyrby,
  Daniel~C. Alexander, and Jean-Philippe Thiran.
\newblock {Accelerated Microstructure Imaging via Convex Optimization (AMICO)
  from diffusion MRI data}.
\newblock {\em Neuroimage}, 105:32--44, 2015.

\bibitem{Zhang2012NODDI}
Hui Zhang, Torben Schneider, Claudia~A. Wheeler-Kingshott, and Daniel~C.
  Alexander.
\newblock {NODDI: Practical \textit{in vivo} neurite orientation dispersion and
  density imaging of the human brain}.
\newblock {\em Neuroimage}, 61:1000--1016, 2012.

\bibitem{Wassermann2016WMQL}
Demian Wassermann, Nikos Makris, Yogesh Rathi, Martha Shenton, Ron Kikinis,
  Marek Kubicki, and Carl-Fredrik Westin.
\newblock {The white matter query language: a novel approach for describing
  human white matter anatomy}.
\newblock {\em Brain Struct. Funct.}, 221:4705--4721, 2016.

\bibitem{Yendiki2011TRACULA}
Anastasia Yendiki, Patricia Panneck, Priti Srinivasan, Allison Stevens, Lilla
  Z{\"{o}}llei, Jean Augustinack, Ruopeng Wang, David Salat, Stefan Ehrlich,
  Tim Behrens, Saad Jbabdi, Randy Gollub, and Bruce Fischl.
\newblock {Automated probabilistic reconstruction of white-matter pathways in
  health and disease using an atlas of the underlying anatomy}.
\newblock {\em Front. Neuroinform.}, 5:23, 2011.

\bibitem{Cieslak2021QSIPrep}
Matthew Cieslak, Philip~A. Cook, Xiaosong He, Fang-Cheng Yeh, Thijs Dhollander,
  Azeez Adebimpe, Geoffrey~K. Aguirre, Danielle~S. Bassett, Richard~F. Betzel,
  Josiane Bourque, Laura~M. Cabral, Christos Davatzikos, John~A. Detre, Eric
  Earl, Mark~A. Elliott, Shreyas Fadnavis, Damien~A. Fair, Will Foran,
  Panagiotis Fotiadis, Eleftherios Garyfallidis, Barry Giesbrecht, Ruben~C.
  Gur, Raquel~E. Gur, Max~B. Kelz, Anisha Keshavan, Bart~S. Larsen, Beatriz
  Luna, Allyson~P. Mackey, Michael~P. Milham, Desmond~J. Oathes, Anders
  Perrone, Adam~R. Pines, David~R. Roalf, Adam Richie-Halford, Ariel Rokem,
  Valerie~J. Sydnor, Tinashe~M. Tapera, Ursula~A. Tooley, Jean~M. Vettel,
  Jason~D. Yeatman, Scott~T. Grafton, and Theodore~D. Satterthwaite.
\newblock {QSIPrep: an integrative platform for preprocessing and
  reconstructing diffusion MRI data}.
\newblock {\em Nat. Methods}, 18:775--778, 2021.

\bibitem{Cieslak2026HBCD}
Matthew Cieslak, M.~Okan Irfanoglu, Steven~L. Meisler, Taylor Salo, Adam
  Raikes, Philip~A Cook, Ai~Wern Chung, Erik~G. Lee, Ruolin Li, Xu~Li, Diliana
  Pecheva, Damien~A. Fair, Christopher~D. Smyser, Michael~P. Harms, Bennett~A.
  Landman, Jessica Wisnowski, Hao Huang, Andrew~L. Alexander, and Theodore~D.
  Satterthwaite.
\newblock {Diffusion MRI Processing in the HEALthy Brain and Child Development
  Study: Innovations and Applications}.
\newblock {\em Dev. Cogn. Neurosci.}, page 101838, 2026.
\newblock In press.

\bibitem{Theaud2020TractoFlow}
Guillaume Theaud, Jean-Christophe Houde, Arnaud Bor{\'{e}}, Fran{\c{c}}ois
  Rheault, Felix Morency, and Maxime Descoteaux.
\newblock {TractoFlow: A robust, efficient and reproducible diffusion MRI
  pipeline leveraging Nextflow \& Singularity}.
\newblock {\em Neuroimage}, 218:116889, 2020.

\bibitem{Yeh2025DSIStudio}
Fang-Cheng Yeh.
\newblock {DSI Studio: an integrated tractography platform and fiber data hub
  for accelerating brain research}.
\newblock {\em Nat. Methods}, 22:1617--1619, 2025.

\bibitem{Leemans2009ExploreDTI}
Alexander Leemans, Ben Jeurissen, Jan Sijbers, and Derek~K. Jones.
\newblock {ExploreDTI}: A graphical toolbox for processing, analyzing, and
  visualizing diffusion {MR} data, 2009.
\newblock Proceedings of the 17th Annual Meeting of ISMRM, Abstract 3537.

\bibitem{Norton2017SlicerDMRI}
Isaiah Norton, Walid~Ibn Essayed, Fan Zhang, Sonia Pujol, Alex Yarmarkovich,
  Alexandra~J. Golby, Gordon Kindlmann, Demian Wassermann, Raul San~Jose
  Estepar, Yogesh Rathi, Steve Pieper, Ron Kikinis, Hans~J. Johnson,
  Carl-Fredrik Westin, and Lauren~J. O'Donnell.
\newblock {SlicerDMRI: Open Source Diffusion MRI Software for Brain Cancer
  Research}.
\newblock {\em Cancer Res.}, 77:e101--e103, 2017.

\bibitem{DiTommaso2017Nextflow}
Paolo Di~Tommaso, Maria Chatzou, Evan~W Floden, Pablo~Prieto Barja, Emilio
  Palumbo, and Cedric Notredame.
\newblock {Nextflow enables reproducible computational workflows}.
\newblock {\em Nat. Biotechnol.}, 35:316--319, 2017.

\bibitem{Fukutomi2018CorticalNODDI}
Hikaru Fukutomi, Matthew~F. Glasser, Hui Zhang, Joonas~A. Autio, Timothy~S.
  Coalson, Tomohisa Okada, Kaori Togashi, David~C. Van~Essen, and Takuya
  Hayashi.
\newblock {Neurite imaging reveals microstructural variations in human cerebral
  cortical gray matter}.
\newblock {\em Neuroimage}, 182:488--499, 2018.

\bibitem{Fischl2012FreeSurfer}
Bruce Fischl.
\newblock {FreeSurfer}.
\newblock {\em Neuroimage}, 62:774--781, 2012.

\bibitem{Fischl2000CorticalThickness}
Bruce Fischl and Anders~M. Dale.
\newblock {Measuring the thickness of the human cerebral cortex from magnetic
  resonance images}.
\newblock {\em Proc. Natl Acad. Sci. USA}, 97:11050--11055, 2000.

\bibitem{Fischl1999Inflation}
Bruce Fischl, Martin~I. Sereno, and Anders~M. Dale.
\newblock {Cortical surface-based analysis. II: Inflation, flattening, and a
  surface-based coordinate system}.
\newblock {\em Neuroimage}, 9:195--207, 1999.

\bibitem{Fischl1999SphericalReg}
Bruce Fischl, Martin~I. Sereno, Roger~B.H. Tootell, and Anders~M. Dale.
\newblock {High-resolution intersubject averaging and a coordinate system for
  the cortical surface}.
\newblock {\em Hum. Brain Mapp.}, 8:272--284, 1999.

\bibitem{Desikan2006DKAtlas}
Rahul~S. Desikan, Florent S{\'{e}}gonne, Bruce Fischl, Brian~T. Quinn,
  Bradford~C. Dickerson, Deborah Blacker, Randy~L. Buckner, Anders~M. Dale,
  R.~Paul Maguire, Bradley~T. Hyman, Marilyn~S. Albert, and Ronald~J. Killiany.
\newblock {An automated labeling system for subdividing the human cerebral
  cortex on MRI scans into gyral based regions of interest}.
\newblock {\em Neuroimage}, 31:968--980, 2006.

\bibitem{Destrieux2010Atlas}
Christophe Destrieux, Bruce Fischl, Anders Dale, and Eric Halgren.
\newblock {Automatic parcellation of human cortical gyri and sulci using
  standard anatomical nomenclature}.
\newblock {\em Neuroimage}, 53:1--15, 2010.

\bibitem{Smith2004FSL}
Stephen~M. Smith, Mark Jenkinson, Mark~W. Woolrich, Christian~F. Beckmann,
  Timothy~E.J. Behrens, Heidi Johansen-Berg, Peter~R. Bannister, Marilena
  De~Luca, Ivana Drobnjak, David~E. Flitney, Rami~K. Niazy, James Saunders,
  John Vickers, Yongyue Zhang, Nicola De~Stefano, J.~Michael Brady, and Paul~M.
  Matthews.
\newblock {Advances in functional and structural MR image analysis and
  implementation as FSL}.
\newblock {\em Neuroimage}, 23:S208--S219, 2004.

\bibitem{Xue2023SupWMA}
Tengfei Xue, Fan Zhang, Chaoyi Zhang, Yuqian Chen, Yang Song, Alexandra~J.
  Golby, Nikos Makris, Yogesh Rathi, Weidong Cai, and Lauren~J. O'Donnell.
\newblock {Superficial white matter analysis: An efficient point-cloud-based
  deep learning framework with supervised contrastive learning for consistent
  tractography parcellation across populations and dMRI acquisitions}.
\newblock {\em Med. Image Anal.}, 85:102759, 2023.

\bibitem{Gorgolewski2011Nipype}
Krzysztof Gorgolewski, Christopher~D. Burns, Cindee Madison, Dav Clark,
  Yaroslav~O. Halchenko, Michael~L. Waskom, and Satrajit~S. Ghosh.
\newblock {Nipype: A Flexible, Lightweight and Extensible Neuroimaging Data
  Processing Framework in Python}.
\newblock {\em Front. Neuroinform.}, 5:13, 2011.

\bibitem{Koster2012Snakemake}
Johannes K{\"{o}}ster and Sven Rahmann.
\newblock {Snakemake; a scalable bioinformatics workflow engine}.
\newblock {\em Bioinformatics}, 28:2520--2522, 2012.

\bibitem{Mualem2001Backfilling}
A.W. Mu'alem and D.G. Feitelson.
\newblock {Utilization, predictability, workloads, and user runtime estimates
  in scheduling the IBM SP2 with backfilling}.
\newblock {\em IEEE Trans. Parallel Distrib. Syst.}, 12:529--543, 2001.

\bibitem{ManzanoPatron2024Denoising}
Jose~Pedro Manzano~Patron, Steen Moeller, Jesper L.~R. Andersson, Kamil
  Ugurbil, Essa Yacoub, and Stamatios~N. Sotiropoulos.
\newblock {Denoising diffusion MRI: Considerations and implications for
  analysis}.
\newblock {\em Imaging Neurosci.}, 2:imag\char45 2\char45 00060, 2024.

\bibitem{ManzanoPatron2026EDDEN}
Jose~Pedro Manzano~Patron, Steen Moeller, Jesper L.~R. Andersson, Kamil
  Ugurbil, Essa Yacoub, and Stamatios~N. Sotiropoulos.
\newblock {EDDEN: Evaluation of Diffusion MRI DENoising}.
\newblock OpenNeuro, version 1.0.8, 2026.

\bibitem{Li2016dcm2niix}
Xiangrui Li, Paul~S. Morgan, John Ashburner, Jolinda Smith, and Christopher
  Rorden.
\newblock {The first step for neuroimaging data analysis: DICOM to NIfTI
  conversion}.
\newblock {\em J. Neurosci. Methods}, 264:47--56, 2016.

\bibitem{Lo2010ConnectomeAD}
Chun-Yi Lo, Pei-Ning Wang, Kun-Hsien Chou, Jinhui Wang, Yong He, and Ching-Po
  Lin.
\newblock {Diffusion tensor tractography reveals abnormal topological
  organization in structural cortical networks in Alzheimer's disease}.
\newblock {\em J. Neurosci.}, 30:16876--16885, 2010.

\bibitem{Schilling2023SWMAging}
Kurt~G. Schilling, Derek Archer, Fang-Cheng Yeh, Francois Rheault, Leon~Y. Cai,
  Andrea Shafer, Susan~M. Resnick, Timothy Hohman, Angela Jefferson, Adam~W.
  Anderson, Hakmook Kang, and Bennett~A. Landman.
\newblock {Short superficial white matter and aging: A longitudinal multi-site
  study of 1293 subjects and 2711 sessions}.
\newblock {\em Aging Brain}, 3:100067, 2023.

\bibitem{He2025DeepNuParc}
Haolin He, Ce~Zhu, Le~Zhang, Yipeng Liu, Xiao Xu, Yuqian Chen, Leo Zekelman,
  Jarrett Rushmore, Yogesh Rathi, Nikos Makris, Lauren~J. O'Donnell, and Fan
  Zhang.
\newblock {DeepNuParc: A novel deep clustering framework for fine-scale
  parcellation of brain nuclei using diffusion MRI tractography}.
\newblock {\em Neuroimage}, 319:121421, 2025.

\bibitem{Vogt2020CorticalAD}
Nicholas~M. Vogt, Jack~F. Hunt, Nagesh Adluru, Douglas~C. Dean, Sterling~C.
  Johnson, Sanjay Asthana, John-Paul~J. Yu, Andrew~L. Alexander, and Barbara~B.
  Bendlin.
\newblock Cortical microstructural alterations in mild cognitive impairment and
  alzheimer's disease dementia.
\newblock {\em Cereb. Cortex}, 30(5):2948--2960, 2020.

\bibitem{Vogt2022AmyloidTau}
Nicholas~M. Vogt, Jack F.~V. Hunt, Nagesh Adluru, Yue Ma, Carol~A. Van~Hulle,
  Douglas~C. Dean, Steven~R. Kecskemeti, Nathaniel~A. Chin, Cynthia~M.
  Carlsson, Sanjay Asthana, Sterling~C. Johnson, Gwendlyn Kollmorgen, Richard
  Batrla, Norbert Wild, Katharina Buck, Henrik Zetterberg, Andrew~L. Alexander,
  Kaj Blennow, and Barbara~B. Bendlin.
\newblock Interaction of amyloid and tau on cortical microstructure in
  cognitively unimpaired adults.
\newblock {\em Alzheimers Dement.}, 18(1):65--76, 2022.

\bibitem{Preziosa2022CorticalMS}
Paolo Preziosa, Elisabetta Pagani, Raffaello Bonacchi, Laura Cacciaguerra,
  Andrea Falini, Maria~A. Rocca, and Massimo Filippi.
\newblock In vivo detection of damage in multiple sclerosis cortex and cortical
  lesions using {NODDI}.
\newblock {\em J. Neurol. Neurosurg. Psychiatry}, 93(6):628--636, 2022.

\bibitem{Pasternak2012FreeWaterSchiz}
Ofer Pasternak, Carl-Fredrik Westin, Sylvain Bouix, et~al.
\newblock Excessive extracellular volume reveals a neurodegenerative pattern in
  schizophrenia onset.
\newblock {\em J. Neurosci.}, 32(48):17365--17372, 2012.

\bibitem{Margoni2022NODDIMS}
Monica Margoni, Umberto Villani, Erica Silvestri, et~al.
\newblock Quantification of normal-appearing white matter damage in early
  relapse-onset multiple sclerosis through neurite orientation dispersion and
  density imaging.
\newblock {\em Mult. Scler. Relat. Disord.}, 58:103396, 2022.

\bibitem{Wang2011DKIPD}
Jiun-Jie Wang, Wey-Yil Lin, Chin-Song Lu, et~al.
\newblock Parkinson disease: Diagnostic utility of diffusion kurtosis imaging.
\newblock {\em Radiology}, 261(1):210--217, 2011.

\bibitem{Zhang2018Autism}
Fan Zhang, Peter Savadjiev, Weidong Cai, Yang Song, Yogesh Rathi, Birkan Tunc,
  Drew Parker, Tina Kapur, Robert~T. Schultz, Nikos Makris, Ragini Verma, and
  Lauren~J. O'Donnell.
\newblock {Whole brain white matter connectivity analysis using machine
  learning: an application to autism}.
\newblock {\em Neuroimage}, 172:826--837, 2018.

\bibitem{Levitt2023Psychosis}
J.~J. Levitt, F.~Zhang, M.~Vangel, P.~G. Nestor, Y.~Rathi, S.~Cetin-Karayumak,
  M.~Kubicki, M.~J. Coleman, K.~E. Lewandowski, D.~J. Holt, M.~Keshavan,
  S.~Bouix, D.~{\"O}ng{\"u}r, A.~Breier, M.~E. Shenton, and L.~J. O'Donnell.
\newblock {The organization of frontostriatal brain wiring in non-affective
  early psychosis compared with healthy subjects using a novel diffusion
  imaging fiber cluster analysis}.
\newblock {\em Mol. Psychiatry}, 28:2301--2311, 2023.

\bibitem{Levitt2026Affective}
J.~J. Levitt, F.~Zhang, M.~Vangel, P.~G. Nestor, Y.~Rathi, S.~Cetin-Karayumak,
  M.~Kubicki, O.~Pasternak, M.~J. Coleman, K.~E. Lewandowski, D.~J. Holt,
  M.~Keshavan, S.~Bouix, D.~{\"O}ng{\"u}r, A.~Breier, M.~E. Shenton, and L.~J.
  O'Donnell.
\newblock {Diagnostic and sex effects on frontostriatal brain wiring structural
  organization in early psychosis affective subjects compared to healthy
  controls}.
\newblock {\em Mol. Psychiatry}, 31:6498--6509, 2026.

\bibitem{Joo2025Schizophrenia}
Sung~Woo Joo, Young~Tak Jo, Soojin Ahn, Young~Jae Choi, Woohyeok Choi,
  Sang~Kyoung Kim, Soohyun Joe, and Jungsun Lee.
\newblock {Structural impairment in superficial and deep white matter in
  schizophrenia}.
\newblock {\em Acta Neuropsychiatr.}, 37:e24, 2025.

\bibitem{Wang2025SWMAD}
Shuyue Wang, Fan Zhang, Qingze Zeng, Hui Hong, Yao Zhang, Linyun Xie, Miao Lin,
  Yeerfan Jiaerken, Xinfeng Yu, Ruiting Zhang, Xiao Luo, Kaicheng Li, Xiaopei
  Xu, Shiva Hassanzadeh-Behbahani, Bin Lin, Jarrett Rushmore, Chao Wang, Yogesh
  Rathi, Nikos Makris, Peiyu Huang, Minming Zhang, Jianzhong Sun, and Lauren~J.
  O'Donnell.
\newblock {Association of Superficial White Matter Microstructure With Cortical
  Pathology Deposition Across Early Stages of the AD Continuum}.
\newblock {\em Neurology}, 105(2):e213666, 2025.

\bibitem{Chen2024TractGeoNet}
Yuqian Chen, Leo~R. Zekelman, Chaoyi Zhang, et~al.
\newblock {TractGeoNet}: A geometric deep learning framework for pointwise
  analysis of tract microstructure to predict language assessment performance.
\newblock {\em Med. Image Anal.}, 94:103120, 2024.

\bibitem{Zekelman2022Language}
Leo~R. Zekelman, Fan Zhang, Nikos Makris, et~al.
\newblock White matter association tracts underlying language and theory of
  mind: An investigation of 809 brains from the human connectome project.
\newblock {\em Neuroimage}, 246:118739, 2022.

\bibitem{Zhang2026SexDifferences}
Fan Zhang, Jarrett Rushmore, Yijie Li, et~al.
\newblock Study of sex differences in the whole brain white matter using
  diffusion {MRI} tractography and suprathreshold fiber cluster statistics.
\newblock {\em Neuroimage Clin.}, 49:103979, 2026.

\bibitem{YildizOzhan2026Pediatric}
Neslihan Yildiz-Ozhan, Benson~S. Ku, Leo~R. Zekelman, et~al.
\newblock Neighborhood opportunity, white matter, and cognition in a large
  pediatric neuroimaging study.
\newblock {\em Transl. Psychiatry}, 16:404, 2026.

\bibitem{Noh2020SurgicalValidation}
Thomas Noh, Parikshit Juvekar, Fan Zhang, Mitali Bose, Sarah Frisken, and
  Alexandra~J. Golby.
\newblock Preliminary clinical validation of multi-tensor tractography and
  automated tract segmentation for surgical planning in brain tumors.
\newblock Neurosurgery, 2020.
\newblock Conference abstract.

\bibitem{Kai2023SAF}
Jason Kai, Michael Mackinley, Ali~R. Khan, and Lena Palaniyappan.
\newblock Aberrant frontal lobe {U}-shaped association fibers in first-episode
  schizophrenia: A 7-tesla diffusion imaging study.
\newblock {\em Neuroimage Clin.}, 38:103367, 2023.

\bibitem{Nie2024SurfaceSWM}
Xinyu Nie, Jialiang Ruan, Maria~Concepcion Garcia~Otaduy, Lea~Tenenholz
  Grinberg, John Ringman, and Yonggang Shi.
\newblock Surface-based probabilistic fiber tracking in superficial white
  matter.
\newblock {\em IEEE Trans. Med. Imaging}, 43(3):1113--1124, 2024.

\bibitem{Horbruegger2019ACTMS}
M.~Horbruegger, K.~Loewe, J.~Kaufmann, M.~Wagner, S.~Schippling, M.~Pawlitzki,
  and M.~A. Schoenfeld.
\newblock Anatomically constrained tractography facilitates biologically
  plausible fiber reconstruction of the optic radiation in multiple sclerosis.
\newblock {\em Neuroimage Clin.}, 22:101740, 2019.

\bibitem{Prescott2014ConnectomeAD}
Jeffrey~W. Prescott, Arnaud Guidon, P.~Murali Doraiswamy, Kingshuk~Roy
  Choudhury, Chunlei Liu, and Jeffrey~R. Petrella.
\newblock The alzheimer structural connectome: Changes in cortical network
  topology with increased amyloid plaque burden.
\newblock {\em Radiology}, 273(1):175--184, 2014.

\bibitem{Hua2023RichClub}
Jessica P.~Y. Hua, Jennifer Cummings, Brian~J. Roach, Susanna~L. Fryer,
  Rachel~L. Loewy, Barbara~K. Stuart, Judith~M. Ford, Sophia Vinogradov, and
  Daniel~H. Mathalon.
\newblock Rich-club connectivity and structural connectome organization in
  youth at clinical high-risk for psychosis and individuals with early illness
  schizophrenia.
\newblock {\em Schizophr. Res.}, 255:110--121, 2023.

\bibitem{Charalambous2019ConnectomeMS}
Thalis Charalambous, Carmen Tur, Ferran Prados, Baris Kanber, Declan~T. Chard,
  Sebastian Ourselin, Jonathan~D. Clayden, Claudia A.~M. Gandini
  Wheeler-Kingshott, Alan~J. Thompson, and Ahmed~T. Toosy.
\newblock Structural network disruption markers explain disability in multiple
  sclerosis.
\newblock {\em J. Neurol. Neurosurg. Psychiatry}, 90(2):219--226, 2019.

\bibitem{Wei2023Glioblastoma}
Yiran Wei, Chao Li, Zaixu Cui, Roxanne~Claudeve Mayrand, Jingjing Zou, Adrianna
  Leanne Kok~Chi Wong, Rohitashwa Sinha, Tomasz Matys, Carola-Bibiane
  Sch{\"o}nlieb, and Stephen~John Price.
\newblock Structural connectome quantifies tumour invasion and predicts
  survival in glioblastoma patients.
\newblock {\em Brain}, 146(4):1714--1727, 2023.

\bibitem{Smolders2025Glioma}
Lars Smolders, Wouter De~Baene, Karin Gehring, Remco van~der Hofstad, Luc
  Florack, and Geert-Jan Rutten.
\newblock Presurgical structural connectivity predicts postsurgical cognitive
  impairment in glioma patients.
\newblock {\em Brain Commun.}, 7(5):fcaf346, 2025.

\end{thebibliography}
